\documentclass[a4paper,onecolumn,10pt,unpublished]{quantumarticle}

\pdfoutput=1

\usepackage[utf8]{inputenc}
\usepackage[english]{babel}
\usepackage[T1]{fontenc}

\usepackage[dvipsnames]{xcolor}
\usepackage[colorlinks=true,urlcolor=Blue,citecolor=Blue,allcolors=Blue]{hyperref}

\addto\captionsenglish{
    \renewcommand{\contentsname}{\large\fontfamily{sans}Contents}
}
\makeatletter
\patchcmd{\l@section}{\addvspace{1.0em \@plus\p@}}{\addvspace{0.75em \@plus\p@}}{}{}
\makeatother
\usepackage{amsmath,amssymb,amsfonts,amsthm}
\usepackage{mathtools,physics,qcircuit,bbm}

\usepackage{bbold}
\DeclareMathAlphabet{\mathbbold}{U}{bbold}{m}{n}
\DeclareMathAlphabet{\mathbb}{U}{msb}{m}{n}

\usepackage{float}
\usepackage{graphicx}
\graphicspath{{./Figures/}}

\usepackage[numbers,sort&compress]{natbib}

\newtheorem{Theorem}{Theorem}
\newtheorem*{Theorem*}{Theorem}

\newtheorem*{Lemma*}{Lemma}

\newtheorem{Proposition}{Proposition}

\DeclareMathOperator{\wt}{wt}
\DeclareMathOperator{\pwt}{pwt}

\title{Applications of invariant theory for CSS codes}

\author{Shiroman Prakash}
\affil{Department of Physics and Computer Science, Dayalbagh Educational Institute, Agra-282005, India}
\author{Michael Zurel}
\affil{Institute for Quantum Computing, University of Waterloo, Waterloo, Ontario N2L 3G1, Canada}
\affil{Department of Applied Mathematics, University of Waterloo, Waterloo, Ontario N2L 3G1, Canada}

\begin{document}

\maketitle

\begin{abstract}
    \vspace{-10pt}
     We compute the invariant theory for certain weight enumerators of stabilizer codes on qubits and qutrits with a complete set of transversal Clifford gates. All such codes are CSS codes constructed from two copies of a self-orthogonal binary or ternary code. We use these results for qutrits to show that there are infinitely many codes that distill qutrit Strange states with cubic noise suppression and non-zero success probability. This includes all qutrit quadratic residue codes of length $n\equiv11\pmod{12}$. We use the invariant theory for qubits and qutrits to obtain linear programming bounds on properties of the codes, including their distance and their performance for magic state distillation. Finally, we use the qubit invariant theory to develop a framework for finding independent quantum constraints on classical self-dual binary codes. Applying it to the putative extremal Type II codes of lengths 72 and 96, we find their genus-two enumerators are consistent with all such constraints; at lengths 120 and 144 the constraints reduce the allowed enumerators substantially.
     \vspace{-15pt}
\end{abstract}

\tableofcontents

\section{Introduction}\label{Section:Introduction}

Magic state distillation~\cite{BravyiKitaev2005} is an important approach to universal fault-tolerant quantum computation. Stabilizer operations, namely Clifford gates, Pauli measurements and the preparation of stabilizer states, are comparatively easy to implement fault-tolerantly, but they can be simulated efficiently on a classical computer~\cite{Gottesman1998}. Universality is achieved by supplying non-stabilizer, or \emph{magic}, states. These are prepared with high error-rate and then purified using only stabilizer operations, which we assume to be both free and noiseless. Several noisy copies are projected onto the code space of a stabilizer code and decoded, and, if successful, the output is a single copy with lower error-rate. Though originally proposed only for qubits, generalizations of the protocol also work for qudits of any prime dimension~\cite{AnwarBrowne2012, CampbellBrowne2012, Campbell2014}. 

Two numbers describe how well a code distills a given magic state: the noise suppression exponent $\nu$, defined by $\epsilon'=O(\epsilon^\nu)$, where $\epsilon$ and $\epsilon'$ are the input and output error rates,\footnote{In general there are $p^2-1$ noise parameters for a qudit of dimension $p$. Twirling~\cite{BravyiKitaev2005} can generically be used to reduce the number of noise parameters from $p^2-1$ to $p-1$ for qudits. For the qutrit Strange state,  which has extra Clifford symmetries, twirling further reduces the number of noise parameters to $1$~\cite{JainPrakash2020}.} and the threshold $\epsilon^*$, the input error rate below which repeated distillation converges to the pure magic state. The exponent $\nu$ plays a role similar to that of the distance in error correction, but apart from special families such as triorthogonal codes~\cite{BravyiHaah2012} it is not simply related to the distance: the $[\![5,1,3]\!]_2$ code, for example, has $\nu=2$.

The threshold, in particular, has been of considerable interest. For both qubits and qudits of odd prime dimension, there is a well-known limit on the best possible threshold associated with any such distillation protocol. Because stabilizer states, and more generally for qudits, states with a non-negative discrete Wigner function can be simulated efficiently, they cannot be used to achieve quantum universality, and so cannot be distilled~\cite{BravyiKitaev2005, Gottesman1998, VeitchEmerson2012,HowardEmerson2014}. One can also show that such states are closed under stabilizer operations directly, without any assumptions about computational power. Very recently, bound magic states were shown to exist for multi-qubit systems~\cite{qubit-paper}, and adapting this method gave Wigner-negative bound states for qudits~\cite{DeSilvaZurel2026,Luo2026}, which give stronger upper bounds on the thresholds of distillation protocols.

We focus in particular on the qutrit Strange state~\cite{vanDamHoward, VeitchEmerson2014}. For this state, depolarizing noise removes all negativity from the Wigner function at $\epsilon=\frac34$, so it has been known for many years that no protocol has a threshold above $\frac34$. More recently, this upper bound on the threshold has been lowered substantially, from $\frac34$ to $\frac35$~\cite{DeSilvaZurel2026}. It is not known whether this bound can be improved. Moreover, the set of non-distillable states is known to be non-convex~\cite{prakash2026contextualitysufficesquantumcomputation}, so it is not simply the convex hull of the known bound states, which makes sharp threshold bounds harder to obtain.

For codes of finite length, the best attainable $\nu$ and $\epsilon^*$ are open questions. Searches over codes of small length~\cite{PrakashSinghal2026} and over families such as the quantum quadratic residue codes~\cite{ZureldeSilva2026} have produced many codes; for example, the $[\![11,1,5]\!]_3$ code from the ternary Golay code has cubic noise suppression and threshold $\epsilon^*\approx0.387$~\cite{Prakash2020Golay}. In this paper we seek to derive independent bounds on the best thresholds and noise-suppression exponents possible for distillation, as a function of code length, using invariant theory and linear programming. These bounds are independent of the argument behind the $\frac35$ bound and depend on $n$. For the codes of most interest, those with $n\equiv11\pmod{12}$, they lie below $\frac35$ at every length we can compute.

Our starting point is the observation of Ref.~\cite{PrakashSinghal2026} that a stabilizer code with a complete set of transversal Clifford gates is a CSS code $D\times D$, built from a single self-orthogonal code $D$, and that its performance for distillation is a function of its weight enumerators. Weight enumerators of self-dual codes are strongly constrained. By Gleason's theorem and its generalizations~\cite{Gleason1971,MacWilliamsMallowsSloane1972,NebeRainsSloane2001,NebeSloane2006}, they lie in the invariant ring of a finite group, and the requirement that their coefficients be non-negative bounds the minimum distance~\cite{MallowsSloane1973,Rains1998Shadow}. Linear programming bounds in the sense of Delsarte~\cite{Delsarte1973} combine such identities with further linear inequalities. Quantum codes have analogous weight enumerators and linear programming bounds~\cite{ShorLaflamme1997,Rains1998QWE,Rains1999QuantumShadow}. 

For qubits, Ref.~\cite{Rall2017} showed that signed weight enumerators characterize magic state distillation, and Ref.~\cite{KalraPrakash2026} used invariant theory to show that infinitely many codes distill $T$-type states with quadratic noise suppression. Ref.~\cite{KalraPrakash2026} also obtained quantum constraints on classical Type~IV (Hermitian self-dual over $\mathbb{F}_4$) codes, and used them to rule out extremal codes of all lengths divisible by $12$, whose existence had been open. Here we carry out the corresponding program for qutrit and qubit CSS codes, and, as in Ref.~\cite{KalraPrakash2026}, we also use it in the reverse direction, to constrain classical binary self-dual codes.

Our main results are the following.
\begin{itemize}
    \item \emph{Invariant theory} (Sec.~\ref{Section:InvariantTheory}). We work with the genus-$2$ weight enumerator of the classical code, which is the complete weight enumerator of the CSS code. For ternary self-dual codes, after identifying each Pauli with its inverse, the relevant group has order $51840$, and its invariant ring is a polynomial ring with generators of degrees $4,6,10,12,18$ (Theorem~\ref{Theorem:QutritGenusTwo}). For $[\![n,1]\!]$ codes we use a marked enumerator of a self-dual extension of $D$, which is a covariant rather than an invariant. We also determine the image of the invariant ring among Pauli weight enumerators (Proposition~\ref{Proposition:QutritPauliWeight}), and summarize the analogous results for qubits.
    \item \emph{Cubic noise suppression} (Sec.~\ref{Section:StrangeDistillation}). We show that infinitely many codes distill the Strange state with at least cubic noise suppression and non-zero success probability (Theorem~\ref{Theorem:StrangeStateDistillation}). They include all qutrit quadratic residue codes of length $n\equiv11\pmod{12}$. A short representation-theoretic argument (Theorem~\ref{Theorem:Mod12}, Sec.~\ref{Section:LPBounds}) shows that $n\bmod12$ decides which lengths can distill at all, and that $n\equiv11\pmod{12}$ is the only residue class in which cubic suppression is generic.

    \item \emph{Linear programming bounds} (Sec.~\ref{Section:LPBounds}). Combining the invariant theory with the non-negativity of counts and of Born-rule probabilities on product states, we bound the distance, the noise suppression exponent and the threshold of $[\![n,1]\!]$ qutrit codes up to length $35$, and up to length $47$ for codes whose self-dual extension has a transitive automorphism group. All bounds are certified in exact arithmetic (Table~\ref{Table:LPBounds}). The results appear to follow simple patterns, which we state as conjectures for general $n$. These bounds are independent of the bound $\epsilon^*\le\frac35$ of Ref.~\cite{DeSilvaZurel2026}. For $n\equiv11\pmod{12}$, the class with generic cubic suppression, every bound in Table~\ref{Table:LPBounds} lies below $\frac35$ and so gives new, length-dependent information; for $n\equiv1\pmod4$ several entries exceed $\frac35$, and there the bound of Ref.~\cite{DeSilvaZurel2026} is stronger.
    \item \emph{Quantum constraints on classical codes} (Sec.~\ref{Section:ExtremalCodes}). A self-dual code defines a stabilizer state, and the Born-rule probabilities of this state against product states must be non-negative. We turn this into a semidefinite condition on the genus-$2$ weight enumerator. We then apply these constraints to weight enumerators of extremal self-dual codes for which existence is an open problem. The genus-$2$ enumerators of the putative extremal $[72,36,16]$ and $[96,48,20]$ Type~II codes survive our quantum conditions (Theorem~\ref{Theorem:TypeIIExtremalCompatibility} and Proposition~\ref{Proposition:TypeII96}), providing a new non-trivial check  consistent with their existence. At lengths $120$ and $144$, the condition considerably reduces the freedom left in the enumerator of an extremal code.
\end{itemize}

The paper is organized as follows. Section~\ref{Section:Background} reviews classical and quantum codes, their weight enumerators, and magic state distillation. Section~\ref{Section:InvariantTheory} develops the invariant theory. Section~\ref{Section:StrangeDistillation} proves Theorem~\ref{Theorem:StrangeStateDistillation}, Sec.~\ref{Section:LPBounds} presents the linear programming bounds, and Sec.~\ref{Section:ExtremalCodes} the constraints on classical extremal codes. We conclude in Sec.~\ref{Section:Discussion}. Explicit generators are given in the appendix.

\section{Background}\label{Section:Background}

\subsection{Classical codes}

A classical $[n,k,d]_q$ linear code is a $k$-dimensional subspace of $\mathbb{F}_q^n$ where $q=p^m$ is a prime power. Here $n$ is the length of the code, $k$ is the dimension, $q$ is the alphabet size, and $d=\min\{\wt(v):v\in C\setminus\{0\}\}$ is the minimum distance of the code, where $\wt(v)=|\{j:v_j\ne0\}|$ is the Hamming weight of the vector $v$. For notational convenience, when the distance is not relevant, the notation $[n,k]_q$ is also used. The dual of an $[n,k]_q$ code $C$ is the $[n,n-k]_q$ code
\begin{equation}
    C^\perp=\{v\in\mathbb{F}_q^n:\langle u,v\rangle=0\;\forall u\in C\}.
\end{equation}
A code is called self-orthogonal if $C\subset C^\perp$, and it is called self-dual if $C=C^\perp$.

The dual code, along with self-orthogonality and self-duality, can be defined with respect to any inner product on $\mathbb{F}_q^n$. By default, it is assumed to be the standard (Euclidean) inner product
\begin{equation}
    \langle u,v\rangle_E=\sum_{j=1}^nu_jv_j.
\end{equation}
For certain applications, the Hermitian inner product is also used. When $q=r^2$ is a square, the Hermitian inner product is defined as
\begin{equation}
    \langle u,v\rangle_H=\sum_{j=1}^n\bar{u}_jv_j,
\end{equation}
where $\bar{x}=x^r\in\mathbb{F}_q$.

\subsubsection{Weight enumerators}

A useful invariant of a code is its Hamming weight enumerator polynomial (often simply called the weight enumerator), defined as
\begin{equation}\label{Eq:HammingWE}
    W_C(x,y)=\sum_{v\in C}x^{n-wt(v)}y^{wt(v)}=\sum_{w=0}^nA_wx^{n-w}y^w,
\end{equation}
where the coefficients $A_w:=|\{v\in C:wt(v)=w\}|$ count the number of code words of weight $w$. The weight enumerator of a code $C$ is related to that of its dual code $C^\perp$ by the MacWilliams identity~\cite{MacWilliams1963},
\begin{equation}
    W_{C^\perp}(x,y)=\frac{1}{|C|}W_C(x+(q-1)y,x-y).
\end{equation}

For non-binary codes, the complete weight enumerator provides more fine-grained information. It is defined as
\begin{equation}\label{Eq:CompleteWE}
    \tilde{W}_C(\vec{x})=\sum_{v\in C}\prod_{a\in\mathbb{F}_q}x_a^{\wt_a(v)}
\end{equation}
where $\wt_a(v)=|\{j:v_j=a\}|$. That is, it is a polynomial with a variable for each element of $\mathbb{F}_q$, and the coefficients count the number of code words with a given number of each $\mathbb{F}_q$ element.

The genus-$2$ weight enumerator counts the weights of pairs of code words. For a binary code, it is defined as
\begin{equation}
    W_{C\times C}(x_{00},x_{10},x_{01},x_{11})=\sum_{(u,v)\in C\times C}x_{00}^{\wt_{00}(u,v)}x_{10}^{\wt_{10}(u,v)}x_{01}^{\wt_{01}(u,v)}x_{11}^{\wt_{11}(u,v)},
\end{equation}
where $\wt_{ab}(u,v)$ counts the number of coordinates $j$ where $u_j=a$ and $v_j=b$. Equivalently, it can be written as
\begin{equation}\label{Eq:GenusTwoWE}
    W_{C\times C}(x_{00},x_{10},x_{01},x_{11})=\sum_\alpha A_\alpha x_{00}^{\alpha_{00}}x_{10}^{\alpha_{10}}x_{01}^{\alpha_{01}}x_{11}^{\alpha_{11}},
\end{equation}
where $\alpha$ runs over all $4$-tuples of non-negative integers that sum to $n$ and $A_\alpha$ counts the number of codeword pairs $(u,v)\in C\times C$ with $(\wt_{00}(u,v),\wt_{10}(u,v),\wt_{01}(u,v),\wt_{11}(u,v))=\alpha$. For non-binary codes, there is a genus-$2$ Hamming weight enumerator with four variables like Eq.~\eqref{Eq:GenusTwoWE}, and a genus-$2$ complete weight enumerator with $q^2$ variables.

\subsubsection{Gleason's theorem}\label{Section:GleasonsTheorem}

Properties of codes can be used to constrain their weight enumerators. A classic example of this is Gleason's theorem for Type~II codes~\cite{Gleason1971}. Type~II codes are binary self-dual codes with the property that all code words have Hamming weight divisible by $4$. Since the codes are self-dual, the MacWilliams identity, rather than being a relation between the weight enumerator of the code and that of its dual, becomes an identity satisfied by the weight enumerator of the code itself, namely,
\begin{equation}
    W_C(x,y)=\frac{1}{2^{n/2}}W_C(x+y,x-y).
\end{equation}
Furthermore, from the definition Eq.~\eqref{Eq:HammingWE}, we can see that since all code words have weight divisible by $4$, the weight enumerator is invariant under the transformation $y\mapsto iy$, that is,
\begin{equation}
    W_C(x,y)=W_C(x,iy).
\end{equation}

Writing $W_C(\vec{x})$ for the weight enumerator with $\vec{x}=\begin{bmatrix}x&y\end{bmatrix}^T$, the above constraints on the weight enumerator can equivalently be written as
\begin{equation}
    W_C(A\vec{x})=W_C(\vec{x})\quad\forall A\in\langle H,S\rangle
\end{equation}
where
\begin{equation}
    H=\frac{1}{\sqrt{2}}\begin{bmatrix}1&1\\1&-1\end{bmatrix}\qquad\text{and}\qquad S=\begin{bmatrix}1&0\\0&i\end{bmatrix}.
\end{equation}
In other words, $W_C$ lives in the invariant ring of the group $\langle H,S\rangle$, namely,
\begin{equation}\label{Equation:TypeIIRing}
    \mathbb{C}[e_8,g_{24}]
\end{equation}
where
\begin{equation}
    \begin{cases}
        e_8=x^8 + 14x^4y^4 + y^8,\\
        g_{24}=x^{24} + 759x^{16}y^8 + 2576x^{12}y^{12} + 759x^8y^{16} + y^{24}
    \end{cases}
\end{equation}
are the weight enumerators of the $[8,4,4]_2$ extended Hamming code and the $[24,12,8]_2$ extended Golay code respectively.

The group $\langle H,S\rangle$ is called the complex Clifford group in the coding theory literature. It is equal to the single-qubit Clifford group in the quantum computing literature. More generally, when the weight enumerators of a particular family of codes are constrained to the invariant ring of some finite group, that group is called the Clifford-Weil group of that code family~\cite{NebeSloane2006}.

This, together with analogous results for so-called Type~I, Type~III, and Type~IV codes, is the content of Gleason's theorem~\cite{Gleason1971}. In the decades after Gleason's theorem was published, it has been massively generalized with invariant theory methods for constraining the weight enumerators of many different types of self-dual codes and maximally self-orthogonal codes. The results of this program are summarized in the book \emph{Self-Dual Codes and Invariant Theory} by Nebe, Rains, and Sloane~\cite{NebeSloane2006}.

\subsubsection{Extremal codes}

The coefficients of weight enumerator polynomials must be non-negative integers. This fact, together with the constraints provided by invariant theory, provide bounds on the distance of self-dual codes. For the Type~II codes described above, the distance must satisfy $d\le4\lfloor n/24\rfloor+4$. For $d$ larger than this bound, there are no polynomials in the ring Eq.~\eqref{Equation:TypeIIRing} simultaneously satisfying $A_w=0$ for $1\le w < d$ and $A_w\ge0$ for all $w \ge d$.

Similarly, the distance of Type~I codes (i.e., binary self-dual codes without the additional divisibility constraint of Type~II codes) satisfies the bound $d\le4\lfloor n/24\rfloor+4$ for $n\not\equiv22\pmod{24}$ and $d\le4\lfloor n/24\rfloor+6$ for $n\equiv22\pmod{24}$~\cite{Rains1998Shadow}, which improves the earlier bound $d\le2\lfloor n/8\rfloor+2$~\cite{MallowsSloane1973}. The distance of Type~III codes (ternary self-dual codes) satisfies the bound $d\le3\lfloor n/12\rfloor+3$. Codes with distance meeting these bounds are called extremal codes~\cite[Ch.~11]{NebeSloane2006}.

\subsection{Quantum codes}

We restrict our attention to qudits of prime dimension $p$. Denote the Pauli group by $\mathcal{P}$. Up to phases, the Pauli operators can be labelled by the elements of the vector space $\mathbb{F}_p^{2n}$ as
\begin{equation}
    T_{(u,v)}=\begin{cases}
        i^{-u\cdot v}\bigotimes_{j=1}^nZ^{u_j}X^{v_j}\quad&\text{if $p=2$,}\vspace{1em}\\
        \omega^{-u\cdot v/2}\bigotimes_{j=1}^nZ^{u_j}X^{v_j}\quad&\text{if $p$ is odd.}
    \end{cases}\forall(u,v)\in\mathbb{F}_p^n\times\mathbb{F}_p^n
\end{equation}
where in the first case the exponent $-u\cdot v$ is computed mod $4$, and in the second case $\omega=\exp(2\pi i/p)$ and all arithmetic in the exponent is in $\mathbb{F}_p$. The symplectic form on $\mathbb{F}_p^{2n}$, defined as
\begin{equation}
    [(u,v),(u',v')]=u\cdot v'-u'\cdot v,
\end{equation}
computes the commutator of the Pauli operators through the relation
\begin{equation}
    T_{(u,v)}T_{(u',v')}=\omega^{[(u,v),(u',v')]}T_{(u',v')}T_{(u,v)},
\end{equation}
and we define a function $\beta$ to track how commuting Pauli operators compose through
\begin{equation}
    T_{(u,v)}T_{(u',v')}=\omega^{-\beta((u,v),(u',v'))}T_{(u+u',v+v')}.
\end{equation}
for all  $u,v,u',v'\in\mathbb{F}_p^n$ such that $[(u,v),(u',v')]=0$. For odd prime $p$, the Pauli operators satisfy the discrete Weyl relations
\begin{equation}
    T_{(u,v)}T_{(u',v')}=\omega^{[(u,v),(u',v')]/2}T_{(u+u',v+v')},
\end{equation}
and so $\beta\equiv0$. For $p=2$, $\beta$ is more complicated~\cite{RaussendorfFeldmann2023}.

An $[\![n,k]\!]_p$ stabilizer code is a $p^k$-dimensional subspace of the $n$-qudit Hilbert space that is fixed by a stabilizer group---an Abelian subgroup of the Pauli group not containing $a\mathbbm{1}$ for any $a\ne1$. An $[\![n,k]\!]_p$ code is identified with a stabilizer group of order $p^{n-k}$. A stabilizer state is the unique $n$-qudit quantum state fixed by all elements of a maximal stabilizer group, i.e., a stabilizer group of order $p^n$.

In terms of the labels for the Paulis, an $[\![n,k]\!]_p$ stabilizer code is identified with a pair $(I,r)$ where $I\subset\mathbb{F}_p^{2n}$ is an isotropic subspace of dimension $n-k$ (i.e., a subspace on which the symplectic form vanishes), and $r:I\to\mathbb{F}_p$ is a function satisfying
\begin{equation}\label{Eq:StabPhaseConsistency}
    r(u)+r(v)-r(u+v)\equiv-\beta(u,v)\pmod{p}\quad\forall u,v\in I.
\end{equation}
Given such a pair $(I,r)$, the corresponding stabilizer group is $\mathcal{S}_I^r=\{\omega^{-r(v)}T_{v}\;|\; v\in I\}$, and the projector onto the code space is given by
\begin{equation}
    \Pi_I^r=\frac{1}{|I|}\sum_{v\in I}\omega^{-r(v)}T_v.
\end{equation}
The constraint Eq.~\eqref{Eq:StabPhaseConsistency} is required for consistency of the eigenvalues assigned to the Pauli observables labled by $I$, or equivalently, for $\Pi_I^r$ to be a projector onto a non-trivial subspace of the Hilbert space.

A CSS code is a particular type of stabilizer code where the stabilizer group is generated by a set of $Z$-type stabilizers and a set of $X$-type stabilizers. In terms of the labels, the corresponding isotropic subspace can be written as the rowspace of a matrix of the form
\begin{equation}
    \begin{bmatrix}
        \begin{matrix}H_z\\0\end{matrix} & \bigg| & \begin{matrix}0\\H_x\end{matrix}
    \end{bmatrix}
\end{equation}
where $H_z$ labels the $Z$-type stabilizers and $H_x$ labels the $X$-type stabilizers. For a CSS code, we typically also assume that all $Z$- and $X$-type generators get assigned $0$ by the phase function $r$, but this assumption is not strictly necessary.

Weight enumerators can be defined for quantum codes. For a stabilizer code with stabilizer group $\mathcal{S}$ corresponding to the pair $(I,r)$, the weight enumerator is defined as
\begin{equation}\label{Equation:QuantumHammingEnumerator}
    W_I(x,y)=\sum_{v\in I}x^{n-\pwt(v)}y^{\pwt(v)}
\end{equation}
where $v=(v_z,v_x)\in\mathbb{F}_p^n\oplus\mathbb{F}_p^n$ and $\pwt(v)=|\{j:[v_z]_j\ne0\vee[v_x]_j\ne0\}|$ is the Pauli weight of the Pauli operator labeled by $v$. We write $W_I$ here because it depends only on the subspace $I$, not on the function $r:I\to\mathbb{F}_p$. These are sometimes called the Pauli weight enumerators of the code. They are related but not identical to the Shor-Laflamme weight enumerators~\cite{ShorLaflamme1997}. For some applications it is useful to define weight enumerators which also depend on the function $r$, these are called signed or phased weight enumerators~\cite{Rall2017,KalraPrakash2026,ZureldeSilva2026}, but they are not required for our purposes.

Because of the correspondence between stabilizer codes on $p$-dimensional qudits and trace-Hermitian self-orthogonal codes over $\mathbb{F}_{p^2}$~\cite{CalderbankSloane1997,KetkarSarvepalli2006}, the invariant theory that constrains these quantum weight enumerators is the same as that of the corresponding classical codes. For the case $p=2$ it is outlined in~\cite[Ch.~13]{NebeSloane2006}. In some cases, for example when the classical $\mathbb{F}_{p^2}$ code corresponding to a stabilizer code happens to be Hermitian self-orthogonal or $\mathbb{F}_{p^2}$-linear, invariant theory can be used to constrain the codes even further.

We can also define complete weight enumerators for quantum codes. For $p=2$, the complete weight enumerator is
\begin{equation}\label{Equation:QuantumCompleteEnumerator}
    W_I(x_\mathbbm{1},x_X,x_Y,x_Z)=\sum_{v\in I}x_\mathbbm{1}^{\wt_\mathbbm{1}(v)}x_X^{\wt_X(v)}x_Y^{\wt_Y(v)}x_Z^{\wt_Z(v)},
\end{equation}
where
\begin{equation}
    \begin{cases}
        \wt_\mathbbm{1}(v)=|\{j:[v_z]_j=0\wedge[v_x]_j=0\}|\\
        \wt_X(v)=|\{j:[v_z]_j=0\wedge[v_x]_j=1\}|\\
        \wt_Y(v)=|\{j:[v_z]_j=1\wedge[v_x]_j=1\}|\\
        \wt_Z(v)=|\{j:[v_z]_j=1\wedge[v_x]_j=0\}|.
    \end{cases}
\end{equation}
For $p>2$ the definition is similar, but with a variable $x_{a,b}$ for each $(a,b)\in\mathbb{F}_p^2$.

\subsection{Magic state distillation}\label{Section:MSD}

Magic state distillation is the process by which many copies of a noisy magic state are consumed by a protocol comprised of stabilizer operations, in order to produce fewer less noisy copies of the state~\cite{BravyiKitaev2005}. Repeating this procedure allows for the production of nearly pure magic states, which in turn enable universal quantum computation when supplemented with stabilizer operations. This scheme is one the candidates for scalable fault-tolerant quantum computation.

We consider three magic states in particular. For qubits, the $T$-type magic state of Ref.~\cite{BravyiKitaev2005} has Bloch vector $\frac{1}{\sqrt3}(1,1,1)$. It is an eigenstate of the order-$3$ Clifford gate $M_3$ that permutes $X$, $Y$ and $Z$ cyclically. The $H$-type state is the eigenstate of the Hadamard gate, with Bloch vector $\frac{1}{\sqrt2}(1,0,1)$. For qutrits, we consider the Strange state $\ket{S}=(\ket1-\ket2)/\sqrt2$~\cite{VeitchEmerson2014}. Its Pauli expectation values are
\begin{equation}\label{Eq:StrangeExpectations}
    \bra{S}T_a\ket{S}=\begin{cases}1,&a=0,\\-\frac12,&a\in\mathbb{F}_3^2\setminus\{0\}.\end{cases}
\end{equation}
For odd $p$, each single-qudit Clifford gate acts on the Pauli operators by $T_a\mapsto T_{Ma}$ for some $M\in SL(2,\mathbb{F}_p)$, up to a phase, and for each $M$ there is a symplectic Clifford gate $C_M$ with $C_MT_aC_M^\dagger=T_{Ma}$ exactly~\cite{Gross2006}. Since the expectation values Eq.~\eqref{Eq:StrangeExpectations} are the same for all $a\neq0$, $\ketbra{S}{S}$ is invariant under all $24$ symplectic Clifford gates $C_M$.

For odd $p$, it is convenient to describe magic state distillation in terms of the Wigner function~\cite{Wootters1987,Gross2006}. Let $A_0=\sum_j\ketbra{-j}{j}$ be the parity operator on $n$ qudits, and $A_u=T_uA_0T_u^\dagger$ for $u\in\mathbb{F}_p^{2n}$. The Wigner function of a state $\rho$ is $W_\rho(u)=\frac{1}{p^n}\Tr(A_u\rho)$. It is real and it sums to $1$. The Strange state has $W(0)=-\frac13$ and $W(u)=\frac16$ for $u\neq0$. The fact that the Wigner function of $\ket{S}$ takes a negative value is required for it to be a magic state~\cite{VeitchEmerson2012}.

We take the noisy inputs of the magic state distillation protocols to be depolarized copies of the pure target magic state. For the case of Strange states, the noisy inputs are
\begin{equation}\label{Eq:NoisyStrange}
    \rho_S(\epsilon)=(1-\epsilon)\ketbra{S}{S}+\frac\epsilon3 I,
\end{equation}
which have Pauli expectation values $-\frac{1-\epsilon}{2}$ for $a\neq0$. Any single-qutrit state can be brought to this form by twirling, i.e., by applying a uniformly random symplectic Clifford gate $C_M$. The group $SL(2,\mathbb{F}_3)$ acts transitively on the eight non-zero labels $a$, so the twirled state has the same expectation value on all $T_a\neq I$. This value is real because $T_{-a}=T_a^\dagger$, so the twirled state is $\rho_S(\epsilon)$ for some $\epsilon$. The Wigner function of $\rho_S(\epsilon)$ takes only two values,
\begin{equation}\label{Eq:WignerValues}
    W(0)=x:=\frac{4\epsilon-3}{9},\qquad W(u)=y:=\frac{3-\epsilon}{18}\quad(u\neq0).
\end{equation}
It is non-negative if and only if $\epsilon\ge\frac34$. Such states can be simulated efficiently~\cite{VeitchEmerson2012}, so no protocol can have a threshold above the simulability limit $\epsilon=\frac34$. Recently the existence of Wigner-negative bound magic states was demonstrated~\cite{DeSilvaZurel2026,Luo2026}, lowering the bound on the threshold to $\epsilon=\frac35$.

Twirling the inputs is a free operation. If, in addition, the code has a complete set of transversal Clifford gates, then each $C_M^{\otimes n}$ commutes with the code projector and acts on the code space as the logical $C_M$ or as its complex conjugate (Sec.~\ref{Section:Marked}). The complex conjugate of a symplectic Clifford gate is again a symplectic Clifford gate. Since the twirled input $\rho_S(\epsilon)^{\otimes n}$ is invariant under all $C_M^{\otimes n}$, the output is invariant under the logical twirl, and so it is again of the form $\rho_S(\epsilon')$. The protocol is therefore described by a single function $\epsilon'(\epsilon)$.

Similarly, for qubits any state can be mapped to a depolarized $T$ state by twirling by the group generated by the $M_3$ gate. The twirled $T$-type states have Bloch vector $\vec a=\frac{1-2\epsilon}{\sqrt3}(1,1,1)$. Then again, for codes with a transversal $M_3$ gate, the performance of a distillation protocol is determined by the function $\epsilon'(\epsilon)$.

Distillation protocols that map $n$ noisy states to a single purified state can be chosen to have a particular structure~\cite{CampbellBrowne2009}. Let $\Pi$ be the projector onto the code space of an $[\![n,1]\!]$ stabilizer code. We take $n$ copies of $\rho_S(\epsilon)$, measure the stabilizer generators, and accept if all outcomes are trivial. This happens with probability
\begin{equation}\label{Eq:SuccessProbability}
    P_s(\epsilon)=\Tr\bigl(\Pi\rho_S(\epsilon)^{\otimes n}\bigr).
\end{equation}
On acceptance, we decode the code space to a single qudit, which is then in the state $\rho_S(\epsilon')$. The two figures of merit are the \emph{noise suppression exponent} $\nu$, defined by $\epsilon'(\epsilon)=O(\epsilon^\nu)$ as $\epsilon\to0$, and the \emph{threshold} $\epsilon^*$, the largest $\epsilon_0$ such that $\epsilon'(\epsilon)<\epsilon$ for all $0<\epsilon<\epsilon_0$. Below the threshold, iterating the protocol drives the error to zero, and $\nu$ controls how fast.

By Lemma~1 of Ref.~\cite{PrakashSinghal2026}, every $[\![n,1]\!]_p$ stabilizer code that is preserved by $C_M^{\otimes n}$ for every symplectic Clifford gate $C_M$ (i.e., with a complete set of transversal Clifford gates, acting identically on every qudit) is a CSS code whose $Z$- and $X$-type stabilizers are copies of the same self-orthogonal classical code $D\subset\mathbb{F}_p^n$ with $\dim D=\frac{n-1}{2}$. These are the codes we study for Strange state distillation. For qubit $T$-type states, the corresponding class is that of the $M_3$ codes of Ref.~\cite{KalraPrakash2026}, i.e., codes with a transversal $M_3$ gate, which contains the CSS codes constructed from self-orthogonal binary codes.

Theorem~1 of Ref.~\cite{PrakashSinghal2026} expresses the success probability and the output state of a stabilizer code in terms of the complete weight enumerators of the stabilizer group and of the cosets of logical operators, evaluated at the Wigner function of the input. For the Strange state, the Wigner function Eq.~\eqref{Eq:WignerValues} takes only two values, so only Pauli weight enumerators Eq.~\eqref{Equation:QuantumHammingEnumerator} enter~\cite[Cor.~1]{PrakashSinghal2026}. Let $W_I$ and $W_{I^\perp}$ be the Pauli weight enumerators of the stabilizer group and of its normalizer. Then~\cite{ZureldeSilva2026}
\begin{equation}\label{Eq:StrangeOutput}
    P_s(\epsilon)=W_{I^\perp}(x,y),\qquad\epsilon'(\epsilon)=\frac34\left(1+3\frac{W_I(x,y)}{W_{I^\perp}(x,y)}\right),\qquad(x,y)=\Bigl(\frac{4\epsilon-3}{9},\frac{3-\epsilon}{18}\Bigr).
\end{equation}
Equivalently, one can expand $\Pi$ in Pauli operators and use the expectation values of $\rho_S(\epsilon)$. Since $(x+8y,x-y)=(1,\frac{\epsilon-1}{2})$, the MacWilliams identity gives $P_s(\epsilon)=|I|^{-1}W_I(1,\frac{\epsilon-1}{2})$, which is the form used in Sec.~\ref{Section:LPBounds}. Two points will be important. The noiseless point $\epsilon=0$ is $(x,y)=(-\frac13,\frac16)$, where $x+2y=0$ (in general $x+2y=\frac\epsilon3$). The simulability limit $\epsilon=\frac34$ is the point determined by $x=0$. For qubit $T$-type states, the corresponding expressions involve complete weight enumerators evaluated at complex arguments~\cite{Rall2017,KalraPrakash2026}; an example is given in Eq.~\eqref{Eq:PuncturedOutput} below.

\section{Invariant theory for weight enumerators of CSS codes}\label{Section:InvariantTheory}

In this section, we study the weight enumerators of CSS codes whose $X$- and $Z$-type stabilizers are each defined by the same classical code $E$. Codes of this form arise naturally in magic state distillation: as shown in Ref.~\cite{PrakashSinghal2026}, any $[\![n,1]\!]_p$ stabilizer code with a complete set of transversal Clifford gates is of this type. We constrain these weight enumerators using invariant theory for both $[\![n,0]\!]$ and $[\![n,1]\!]$ codes, and for qubits and qutrits.

For the qubits, we consider separately the cases where the classical code forming the $Z$- and $X$-type stabilizers is a Type~I code and a Type~II code. The genus-$2$ invariant theory for Type~I and Type~II codes has been worked out in \cite[Ch.~6]{NebeSloane2006}. For completeness, we include a summary of the results here. The invariant theory for genus-$2$ Type~III codes (and hence qutrit CSS codes) is not included in Ref.~\cite{NebeSloane2006}. We include a derivation below.

The computational results obtained in this section, including group enumerations, Molien series, invariants, and module computations, were produced using the Magma Computer Algebra System~\cite{Magma}. An independent verification of these results using only open source tools, including the Julia programming language~\cite{Julia} and the Oscar Computer Algebra System~\cite{OSCAR,OSCAR-book}, is available at \href{https://github.com/mzurel/CSSInvariantTheory}{github.com/mzurel/CSSInvariantTheory}.

Our presentation is organized as follows. In Sec.~\ref{Section:CSSEnumerators}, we define the enumerators we will use: the genus-$2$ weight enumerator, the Pauli weight enumerator, and the marked enumerator of codes that encode one qudit. In Sec.~\ref{Section:Recipe}, we describe a general procedure for determining the space of possible enumerators, which we then apply to qubits in Sec.~\ref{Section:QubitInvariants} and to qutrits in Sec.~\ref{Section:QutritInvariants}. The results are summarized in Table~\ref{Table:InvariantSummary}. Explicit generators are collected in App.~\ref{Appendix:Generators}.

\subsection{Weight enumerators of \texorpdfstring{$[\![N,0]\!]$}{[[N,0]]} codes}\label{Section:CSSEnumerators}

Let $E \subset \mathbb F_p^N$ be a self dual code. We consider a CSS code whose $X$- and $Z$-type stabilizers are both defined by $E$. The resulting CSS code has parameters $[\![N,0]\!]$ and encodes zero logical qudits. It is, more precisely, a stabilizer state rather than a code. Up to phases, its stabilizer group is
\begin{equation}\label{Eq:CSSStabilizerGroup}
\mathcal{S}_E=\{Z^uX^w\;|\;u,w\in E\},\qquad|\mathcal{S}_E|=|E|^2=p^N.
\end{equation}
Consider any element of $\mathcal{S}_E \sim E\times E$. Write $(u,w)\in E\times E$ as a $2\times N$ array with rows $u$ and $w$; its $j$th column $(u_j,w_j)$ determines the single-qudit Pauli operator $Z^{u_j}X^{w_j}$ acting on qudit $j$.

The variables of the weight enumerators we consider correspond to the type of this operator. For qubits, there are four possible pairs $(a,b)\in\mathbb{F}_p^2$, and we use one variable for each, $x_{ab}$. For qutrits, there are nine possible pairs, but it is convenient to identify each $(a,b)$ with $(-a,-b)$. This leaves only five variables.\footnote{This identification forgets, for example, the difference between $Z$ and $Z^2$ on a given qutrit. From the perspective of magic state distillation, for the CSS codes we consider, there is no loss of generality as long as we assume the input states are twirled. As in Ref.~\cite{JainPrakash2020, PrakashSinghal2026}, these codes have the transversal gate $F^2:\ket j\mapsto\ket{-j}$, which maps the label $(a,b)$ to $(-a,-b)$, and the twirled input states are invariant under it. Their Pauli expectation values and Wigner function therefore take the same value on $(a,b)$ and $(-a,-b)$.} The correspondence between variables, columns and Pauli operators is summarized in Table~\ref{Table:ColumnVariables}.

\begin{table}[H]
    \centering
    \begin{tabular}{|c|c|c|}
        \hline
        variable & column $(u_j,w_j)$ & Pauli\\
        \hline\hline
        $x_{00}$ & $(0,0)$ & $I$\\
        $x_{10}$ & $(1,0)$ & $Z$\\
        $x_{01}$ & $(0,1)$ & $X$\\
        $x_{11}$ & $(1,1)$ & $Y$\\
        \hline
    \end{tabular}
    \quad
    \begin{tabular}{|c|c|c|}
        \hline
        variable & column $(u_j,w_j)$ & Pauli\\
        \hline\hline
        $x_0$ & $(0,0)$ & $I$\\
        $x_1$ & $\pm (1,0)$ & $Z,\,Z^2$\\
        $x_2$ & $\pm (0,1)$ & $X,\,X^2$\\
        $x_3$ & $\pm (1,1)$ & $ZX,\,Z^2X^2$\\
        $x_4$ & $\pm(1,-1)$ & $ZX^2,\,Z^2X$\\
        \hline
    \end{tabular}
    \caption{Mapping between variables of the genus-$2$ weight enumerator, columns of the code $\mathcal{S}_E\sim E\times E$, and local Pauli operators for qubits (left) and qutrits (right).}
    \label{Table:ColumnVariables}
\end{table}

We can now use the weight enumerators of Sec.~\ref{Section:Background}. The stabilizer group $\mathcal{S}_E$ is in one-to-one correspondence with the $\mathbb{F}_{p^2}$-linear code
\begin{equation}\label{Eq:EtensorF}
    E\otimes\mathbb{F}_{p^2}=\{u+\theta w\;|\;u,w\in E\},\qquad\mathbb{F}_{p^2}=\mathbb{F}_p(\theta),
\end{equation}
whose $j$th coordinate $u_j+\theta w_j$ encodes the column $(u_j,w_j)$. The natural enumerator of $\mathcal{S}_E$ is the complete weight enumerator Eq.~\eqref{Eq:CompleteWE} of $E\otimes\mathbb{F}_{p^2}$, with one variable for each element $a+\theta b$ of $\mathbb{F}_{p^2}$. Equivalently, it is the genus-$2$ weight enumerator Eq.~\eqref{Eq:GenusTwoWE} of $E$, generalized from $\mathbb{F}_2$ to $\mathbb{F}_p$, and it is the complete weight enumerator of the stabilizer code in the sense of Ref.~\cite{PrakashSinghal2026}.

Write $\ell(a,b)$ for the label of the column $(a,b)$ in Table~\ref{Table:ColumnVariables}. For qubits $\ell(a,b)$ is the two-digit label $ab$, and for qutrits $\ell(a,b)\in\{0,1,2,3,4\}$. We define
\begin{equation}\label{Eq:GenusTwoEnumerator}
    W_{E\times E}(x)=\sum_{(u,w)\in E\times E}\;\prod_{j=1}^{N}x_{\ell(u_j,w_j)}=\tilde{W}_{E\otimes\mathbb{F}_{p^2}}(\vec{x})\Big|_{x_{a+\theta b}\to x_{\ell(a,b)}}.
\end{equation}

The exponents of each monomial determine the weights of $u$, $w$, and their sum and difference:
\begin{equation}\label{Eq:MonomialWeights}
    \begin{cases}
        x_{00}^{\alpha_{00}}x_{10}^{\alpha_{10}}x_{01}^{\alpha_{01}}x_{11}^{\alpha_{11}} &:\quad \wt(u)=\alpha_{10}+\alpha_{11},\;\wt(w)=\alpha_{01}+\alpha_{11},\;\wt(u+w)=\alpha_{10}+\alpha_{01},\\[8pt]
        x_0^{a}x_1^{b}x_2^{c}x_3^{e}x_4^{f} &:\quad \parbox[]{10cm}{$\wt(u)=b+e+f,\;\wt(w)=c+e+f,\\\wt(u+w)=b+c+e,\;\wt(u-w)=b+c+f$.}
    \end{cases}
\end{equation}
These maps are invertible, so the genus-$2$ enumerator is the same as the joint weight distribution of $u$, $w$, $u+w$ (and $u-w$ for qutrits).

\paragraph{Pauli weight enumerator.} It is important to distinguish two different specializations of $W_{E\times E}$ to a Hamming weight enumerator Eq.~\eqref{Eq:HammingWE}. The first is the Hamming weight enumerator of the classical code $E$ itself, obtained by keeping only the pairs with $w=0$:
\begin{equation}\label{Eq:ClassicalFromGenusTwo}
    W_E(x,y)=W_{E\times E}(x)\Big|_{x_{\ell(0,0)}\to x,\ x_{\ell(1,0)}\to y,\ \text{all other }x_\ell\to0}.
\end{equation}

The second is the Pauli weight enumerator of the stabilizer code~\cite{ShorLaflamme1997,Rains1998QWE}, which records whether or not a stabilizer acts non-trivially on each qudit. Let $\pi$ denote the substitution
\begin{equation}\label{Eq:PauliWeightProjection}
    \pi:\ x_{\ell(0,0)}\mapsto x,\qquad x_{\ell}\mapsto y\quad(\ell\neq\ell(0,0)).
\end{equation}
Applying $\pi$ to $W_{E\times E}$ gives the Hamming weight enumerator of $E\otimes\mathbb{F}_{p^2}$, which is the Pauli weight enumerator of the stabilizer group $\mathcal{S}_E$:
\begin{equation}\label{Eq:PauliWeightEnumerator}
    A_E(x,y):=(\pi W_{E\times E})(x,y)=\sum_{s\in\mathcal{S}_E}x^{N-\wt(s)}y^{\wt(s)}=W_{E\otimes\mathbb{F}_{p^2}}(x,y),
\end{equation}
where $\wt(s)$ denotes the number of qudits on which $s$ acts nontrivially. This is the simple weight enumerator of Ref.~\cite{PrakashSinghal2026}, which, by Corollary~1 there, is the only enumerator needed to study distillation of the qutrit Strange state.

Notice that $W_E$ and $A_E$ are different polynomials. As a very simple example, for the qubit repetition code $i_2=\{00,11\}$ we have $W_{i_2}=x^2+y^2$, while $\mathcal{S}_{i_2}=\{II,ZZ,XX,YY\}$ up to phases, so that $A_{i_2}=x^2+3y^2$.

\subsection{Marked enumerators and \texorpdfstring{$[\![n,1]\!]$}{[[n,1]]} codes}\label{Section:Marked} 

Let us now turn to codes that encode one logical qudit. Let $D\subset\mathbb{F}_p^n$ be a classical self-orthogonal code with $n$ odd and $\dim D=\frac{n-1}{2}$ -- we refer to $D$ as a maximal self-orthogonal code. Using $D$ for both the $X$- and $Z$-type stabilizers gives an $[\![n,1]\!]_p$ CSS code, whose logical operators come from $D^\perp\setminus D$. By Lemma~1 of Ref.~\cite{PrakashSinghal2026}, every $[\![n,1]\!]_p$ stabilizer code with a complete set of transversal Clifford gates is of this form.

Because $D$ is not self-dual, invariant theory does not apply directly to its weight enumerator. For genus-$1$ weight enumerators, a recipe for applying invariant theory to maximal self-orthogonal codes was provided by Mallows and Sloane~\cite{MallowsSloane1974,MallowsSloane1981} (see also Refs.~\cite[\S8]{RainsSloane1998} and~\cite[Thm.~3]{KalraPrakash2026}). The procedure, applied to the codes we are interested in here, is as follows. 

We append one coordinate to construct a self-dual code from $D$, as follows:
\begin{equation}\label{Eq:Extension}
    D^\perp=D+\langle v\rangle,\qquad D'=\langle D\times\{0\},\,(v,1)\rangle\subset\mathbb{F}_p^{n+1}.
\end{equation}
Here $(v,1)$ is orthogonal to $D\times\{0\}$, and $v\cdot v\neq0$, since otherwise $D^\perp$ would be self-orthogonal and hence contained in $D$. Physically, this corresponds to constructing an $n+1$ qudit Choi state from the $[\![n,1]\!]$ code, viewed as a channel.

For qubits, every word of $D$ has even weight, so $\mathbf{1}\in D^\perp$, and $\mathbf{1}\notin D$ because $n$ is odd. We take $v=\mathbf{1}$. This means $v\cdot v=1$, so $D'$ is self-dual of length $N=n+1$. For qutrits, $v\cdot v\in\{1,2\}$, and we need to be a bit more careful. If $v\cdot v=2$, then $(v,1)\cdot(v,1)=0$ and again $D'$ is self-dual. If $v\cdot v=1$, then $D'$ is not self-dual with respect to the usual inner product, and is instead self-dual with respect to the \textit{twisted form},
\begin{equation}\label{Eq:TwistedForm}
    \langle u,w\rangle_{\mathrm{tw}}=\sum_{j=1}^{n}u_jw_j-u_{n+1}w_{n+1}.
\end{equation}

The value of $n \bmod 4$ determines which of these two cases occur. Recall that a ternary code that is self-dual for the usual inner product has length divisible by $4$~\cite{NebeSloane2006}. If $v\cdot v=-1$, then $D'$ is such a code, of length $n+1$, so $n\equiv3\pmod4$. If $v\cdot v=1$, replace each codeword $(u,c)\in D'$, where $c$ is the last coordinate, by $(u,c,c,0)$, and add the vector $(0,\dots,0,1,-1,1)$ to the code. Since $c^2+c^2=-c^2$ in $\mathbb{F}_3$, this gives a code of length $n+3$ that is self-dual for the usual inner product\footnote{In Choi--Jamio\l{}kowski language, $D'$ describes the Choi state of the $[\![n,1]\!]_3$ code, with the last coordinate the reference qutrit. When $v\cdot v=1$, transversal Clifford gates act on the reference qutrit by complex-conjugate gates, which is why $D'$ is self-dual only for the twisted form. The construction above encodes the reference qutrit into the $[\![3,1]\!]_3$ CSS code with $D_3=\langle(1,-1,1)\rangle$ and logical vector $v_3=(1,1,0)$. Since $v_3\cdot v_3=-1$, the transversal gates of this code also act on its logical qutrit by complex conjugates, and the two complex conjugations cancel. The result is an ordinary self-dual CSS stabilizer state on $n+3$ qutrits.}, so $n+3\equiv0\pmod4$, i.e., $n\equiv1\pmod4$. In general $v$ need not be the all-ones vector $\mathbf{1}$; if it is, then $v\cdot v\equiv n\pmod3$, which is consistent only for $n\equiv \pm 1 \pmod{12}$.

The twist reflects the need for an $n$-dependent sign in the choice of logical operators. The transversal Clifford gates act on the $Z$- and $X$-parts of every stabilizer by the same matrix, so the logical operators compatible with them are built from the same vector $v$: $Z_L=T_{(v,0)}$ and $X_L=T_{(0,v)}$, which are $Z^{\otimes n}$ and $X^{\otimes n}$ when $v=\mathbf{1}$. These satisfy
\begin{equation}\label{Eq:LogicalCommutation}    Z_LX_L=\omega^{v\cdot v}X_LZ_L.
\end{equation}
The Pauli operators acting on the logical qutrit must satisfy $\bar{Z}\bar{X}=\omega \bar{X}\bar{Z}$. The sign of $v\cdot v$ cannot be changed by rescaling $v\to \lambda v$, which multiplies $v\cdot v$ by $\lambda^2$. If $v\cdot v=1$, we may choose $(\bar{Z},\bar{X})=(Z_L,X_L)$, and the transversal gates act on the code space as the corresponding single-qutrit gates. If $v\cdot v=-1$, we must instead choose $(\bar{Z}^{-1},\bar{X})=(Z_L,X_L)$ to obtain the correct commutation relation. The transversal gates then act as the complex conjugates of the corresponding gates.

Because the appended coordinate is distinguished from the others, we give it its own set of variables $z_\ell$ in the marked enumerator of $D'$, defined as
\begin{equation}\label{Eq:MarkedEnumerator}
    \begin{gathered}
    W(x;z)=\sum_{(u,w)\in D'\times D'}\Bigl(\prod_{j=1}^{n}x_{\ell(u_j,w_j)}\Bigr)z_{\ell(u_{n+1},w_{n+1})}=\sum_{\ell}z_\ell F_\ell(x),\\
    F_{\ell(0,0)}=W_{D\times D},\qquad\sum_\ell F_\ell=W_{D^\perp\times D^\perp}.
    \end{gathered}
\end{equation}

Let us discuss the interpretation of the polynomials $F_\ell$. The coefficient of $z_{\ell(0,0)}$ counts the pairs whose appended coordinates both vanish, and is the weight enumerator of the stabilizer group of the $[\![n,1]\!]$ code.  Each $F_\ell$ with $\ell\neq\ell(0,0)$ is an enumerator of the corresponding logical coset of $D\times D$, which are the quantities entering Theorem~1(b) of Ref.~\cite{PrakashSinghal2026}. 

When the automorphism group of $D'$ is transitive on coordinates, we say the code is homogeneous. For such code, the marked enumerator does not depend on which coordinate is marked, and summing over the $N$ choices of marked coordinate gives the genus-$2$ version of Prange's theorem~\cite{MacWilliamsSloane1977},
\begin{equation}\label{Eq:GenusTwoPrange}
    W(x;z)=\frac{1}{N}\sum_\ell z_\ell\,\frac{\partial W_{D'\times D'}}{\partial x_\ell}(x).
\end{equation}

\subsection{General procedure}\label{Section:Recipe}

We follow the standard procedure to show that weight enumerators of self-dual codes must belong to an invariant ring~\cite{Sloane1977,RainsSloane1998,NebeSloane2006}. Each property of $E$ (self-duality via the MacWilliams identity, divisibility of weights, $u\cdot w=0$, and the freedom to relabel $(u,w)$) translates into a statement about the invariance of $W_{E\times E}$ under a linear map $x\mapsto gx$. So $W_{E\times E}$ lies in the space $\mathbb{C}[x]^G_N$ of degree-$N$ invariants of the finite group $G$ generated by these maps. For the full genus-$2$ enumerator, $G$ is the genus-$2$ Clifford--Weil group, whose invariant ring is spanned by the genus-$2$ enumerators of self-dual codes~\cite{NebeRainsSloane2004,NebeSloane2006,BannaiDoughertyHaradaOura1999}. The dimensions are given by Molien's formula~\cite{Molien1897},
\begin{equation}\label{Eq:Molien}
    \sum_{N\ge0}\dim\mathbb{C}[x]^G_N\,t^N=\frac{1}{|G|}\sum_{g\in G}\frac{1}{\det(I-tg)}.
\end{equation}
The generating function for the dimensions is known as a Molien series. If the Molien series has the form $1/\prod_{i=1}^m(1-t^{d_i})$ and there are $m$ algebraically independent invariants $\theta_1,\dots,\theta_m$ of degrees $d_1,\dots,d_m$, then $\mathbb{C}[\theta_1,\dots,\theta_m]$ and the invariant ring have the same Molien series, so the invariant ring is the polynomial ring $\mathbb{C}[\theta_1,\dots,\theta_m]$~\cite{Stanley1979}. In general, the invariant ring is a free module over such a polynomial subring, and additional (secondary) invariants are needed as module generators~\cite{Sloane1977,Stanley1979,RainsSloane1998}.

When dealing with marked weight enumerators, one can use a similar approach, but one must keep track of the appended coordinate which is special. The marked weight enumerator $W(x;z)$ instead satisfies:
\begin{equation}\label{Eq:CovarianceLaw}
    \begin{cases}
        W(gx;gz)=W(x;z)\quad\forall g\in G&\text{(untwisted)},\\
        W(gx;\bar{g}z)=W(x;z)\quad\forall g\in G&\text{(twisted)}.
    \end{cases}
\end{equation}

Polynomials of degree $n$ in $x$ and linear in $z$ that satisfy Eq.~\eqref{Eq:CovarianceLaw} where $\bar g$ is the complex-conjugate matrix are called covariants. They form a module over $\mathbb{C}[x]^G$, and are counted by

\begin{equation}\label{Eq:CovariantMolien}
    \sum_{n\ge0}\dim(\text{covariants})_n\,t^n=\frac{1}{|G|}\sum_{g\in G}\frac{\chi(g)}{\det(I-tg)},\qquad
    \chi(g)=\begin{cases}\Tr g&\text{untwisted},\\\overline{\Tr g}&\text{twisted}.\end{cases}
\end{equation}

\subsection{Invariant theory for qubit CSS codes}\label{Section:QubitInvariants}

\paragraph{Type~I codes.} The genus-$1$ Clifford-Weil group of Type~I codes is a dihedral group of order $16$, and it is generated by
\begin{equation}
    H=\frac{1}{\sqrt{2}}\begin{bmatrix}1&1\\1&-1\end{bmatrix}\qquad\text{and}\qquad Z=\begin{bmatrix}1&0\\0&-1\end{bmatrix}.
\end{equation}
The corresponding invariant ring is $\mathbb{C}[i_2,e_8]$, where $i_2=x^2+y^2$ is the  weight enumerator of the $[2,1,2]_2$ repetition code, and $e_8$ is as Section~\ref{Section:GleasonsTheorem}.

For the genus-$2$ weight enumerators of Type~I codes, and hence the complete weight enumerators of the corresponding CSS codes, we order the variables as $(x_{00},x_{10},x_{01},x_{11})$, where the first index is the bit of $u$ and the second the bit of $w$. The Clifford-Weil group has order $2304$, and will be denoted by  $G_I$. It is generated by
\begin{equation}
    H\otimes\mathbbm{1}, \; Z\otimes\mathbbm{1},\; (x_{10},x_{01}), \; \text{ and } (x_{10},x_{01},x_{11}),
\end{equation}
where the last two generators are permutations of the variables. The first generator comes from applying the classical binary MacWilliams transform to one of the codes, the second generator follows from the fact that binary self-dual codes have weights divisible by $2$, and the last two generators come from the fact that self-dual CSS codes have a full transversal Clifford group~\cite{DasuBurton2025}.

The corresponding Molien series is
\begin{align}
    \sum_{n=0}^\infty\dim(\mathrm{invariants})_nt^n =& \frac{1+t^{18}}{(1-t^2)(1-t^8)(1-t^{12})(1-t^{24})}\\
    =& 1+t^2+t^4+t^6+2t^8+2t^{10}+3t^{12}+3t^{14}+4t^{16}+O(t^{18}),
\end{align}
and the invariant ring is
\begin{equation}
    \mathbb{C}[i_2,e_8,d_{12}^+,g_{24}]\oplus (d_{10}e_7f_1)^+\mathbb{C}[i_2,e_8,d_{12}^+,g_{24}],
\end{equation}
where $i_2$, $e_8$, and $g_{24}$ are as above, and the other polynomials are listed in Appendix~\ref{Appendix:Generators}. They correspond to codes described in~\cite[\S2.4.1]{NebeSloane2006}.

The invariant ring of Hamming weight enumerators (or equivalently the Pauli weight enumerators of the corresponding CSS codes) is obtained by evaluating these polynomials at $(x_{00},x_{10},x_{01},x_{11})=(x,y,y,y)$. The result is
\begin{equation}
    \mathbb{C}[i_2,d_{12}^+] \oplus e_8\mathbb{C}[i_2] \oplus (d_{10}e_7f_1)^+\mathbb{C}[i_2,d_{12}^+].
\end{equation}

\paragraph{Type~II codes.}

The genus-$1$ invariant theory of Type~II codes is explained in Section~\ref{Section:GleasonsTheorem} above. The Clifford-Weil group is $\langle H,S\rangle$ and has order $192$, and is isomorphic to the single-qubit Clifford group. The invariant ring is $\mathbb{C}[e_8,g_{24}]$ with $e_8$ and $g_{24}$ as described above.

For genus-$2$ weight enumerators of Type~II codes, and the corresponding self-dual CSS codes, the Clifford-Weil group, which we denote $G_{II}$, has order $92160$, and it is generated by $G_I$ together with $S\otimes\mathbbm{1}$. This additional generator accounts for the fact that in each Type~II subcode, all code words now have weights divisible by $4$. The Molien series is
\begin{align}
    \sum_{n=0}^\infty\dim(\mathrm{invariants})_nt^n =& \frac{1+t^{32}}{(1-t^8)(1-t^{24})^2(1-t^{40})}\\
    =& 1 + t^8 + t^{16} + 3t^{24} + 4t^{32} + 5t^{40} + 8t^{48} + 10t^{56} + 12t^{64} + 17t^{72} + O(t^{79}).
\end{align}
The invariant ring is
\begin{equation}
    \mathbb{C}[e_8,g_{24},d_{24}^+,d_{40}^+]\oplus d_{32}^+\mathbb{C}[e_8,g_{24},d_{24}^+,d_{40}^+]
\end{equation}
These polynomials are listed in Appendix~\ref{Appendix:Generators}, and they correspond to codes described in \cite[Ch.~6]{NebeSloane2006}. Again, the invariants corresponding to the Pauli weight enumerators are obtained by evaluating at $(x_{00},x_{10},x_{01},x_{11})=(x,y,y,y)$. The result is
\begin{equation}
    \mathbb{C}[e_8,g_{24}] \oplus d_{24}^+\mathbb{C}[e_8,g_{24}] \oplus d_{32}^+\mathbb{C}[e_8,g_{24}] \oplus d_{40}^+\mathbb{C}[e_8,g_{24}].
\end{equation}

\paragraph{Marked covariants.} For qubits, $D'$ is always self-dual but it need not be doubly-even. If $D$ is doubly-even and $n\equiv7\pmod8$, then $D'$ is also doubly-even, i.e., of Type~II. If $D$ is doubly-even and $n\equiv1\pmod8$, then $D'$ is doubly-even only with respect to the twisted weight $\wt(u_1,\dots,u_n)-\wt(u_{n+1})$. Therefore, the marked enumerator satisfies
\begin{equation}\label{Eq:QubitCovarianceLaw}
    \begin{cases}
        W(gx;gz)=W(x;z)\quad\forall g\in G_I,\\
        W(gx;gz)=W(x;z)\quad\forall g\in G_{II}&\text{if $D$ doubly-even, }n\equiv7\pmod8,\\
        W(gx;\bar gz)=W(x;z)\quad\forall g\in G_{II}&\text{if $D$ doubly-even, }n\equiv1\pmod8,
    \end{cases}
\end{equation}
and their Molien series are given in Table~\ref{Table:InvariantSummary}. The dependence on $n\bmod8$ is also seen in the genus-$1$ results for doubly-even codes~\cite{MallowsSloane1974},~\cite[\S8]{RainsSloane1998} (see also Ref.~\cite{Huffman1979}). As for qutrits, it is equivalent to a statement about the logical operators of the code. For doubly-even $D$, $S^{\otimes n}$ maps $X_L=X^{\otimes n}$ to $Y^{\otimes n}=i^nX_LZ_L$, so it acts as the logical $S^\dagger$ when $n\equiv7\pmod8$ (as for the Steane code) and as the logical $S$ when $n\equiv1\pmod8$. The reference qubit of the Choi state then transforms by $S$ in the untwisted case, and by $S^\dagger$ in the twisted case.

\subsection{Invariant theory for qutrit CSS codes}\label{Section:QutritInvariants}
The genus-$1$ Clifford-Weil group of Type~III codes has order $96$ and is generated by
\begin{equation}
    H_3=\frac{1}{\sqrt{3}}\begin{bmatrix}1&1&1\\1&\omega&\omega^2\\1&\omega^2&\omega\end{bmatrix},\quad D_3=\begin{bmatrix}1&0&0\\0&\omega&0\\0&0&\omega\end{bmatrix},\quad\text{and}\quad P_3=\begin{bmatrix}1&0&0\\0&0&1\\0&1&0\end{bmatrix}.
\end{equation}
The first generator corresponds to the ternary MacWilliams transform, the second enforces the fact that all code words in self-dual ternary codes have weight divisible by $3$, and the third comes from $\mathbb{F}_3$-linearity.  The invariants are described in~\cite[\S7.4.1]{NebeSloane2006}.

In the nine variables $x_{ab}$, the genus-$2$ Clifford--Weil group of Type~III codes has order $207360$ and is generated by $H_3\otimes\mathbbm{1}$,$D_3\otimes\mathbbm{1}$ and the single-qutrit Clifford permutations of $(a,b)$. The $9$-variable genus-$2$ complete weight enumerators are too complicated to work with. To simplify the computations, we identify each pair $(u,w)$ with $(-u,-w)$, which leaves the five variables $x_0,\dots,x_4$ of Table~\ref{Table:ColumnVariables}.

In these variables, let $G_3$ be the group generated by the matrices
\begin{equation}\label{Eq:QutritGroup}
    M_5=\frac13\begin{pmatrix}1&2&2&2&2\\1&-1&2&-1&-1\\1&2&-1&-1&-1\\1&-1&-1&-1&2\\1&-1&-1&2&-1\end{pmatrix},\qquad
    \begin{cases}
        D_{X}=\mathrm{diag}(1,\omega,1,\omega,\omega),\\
        D_{Z}=\mathrm{diag}(1,1,\omega,\omega,\omega),\\
        D_{XZ}=\mathrm{diag}(1,1,1,\omega^2,\omega),
    \end{cases}
\end{equation}
and the permutations
\begin{equation}\label{Eq:QutritGroupPermutations}
    S_A=(x_2\,x_3\,x_4),\qquad S_B=(x_1\,x_2)(x_3\,x_4).
\end{equation}
Here $M_5$ is the MacWilliams transform in these variables. $D_X$ and $D_Z$ correspond to the fact that $u$ and $w$ have weight divisible by $3$, and $D_{XZ}$ corresponds to $u\cdot w=0$. The permutations generate the action of $SL(2,\mathbb{F}_3)$ on $(u,w)$, i.e., the transversal symplectic rotations used to twirl the Strange state~\cite{JainPrakash2020,PrakashSinghal2026}. $G_3$ is the image of the genus-$2$ Clifford--Weil group of ternary self-dual codes~\cite{NebeRainsSloane2004,NebeSloane2006} on polynomials that are symmetric under $(u,w)\to(-u,-w)$.

The MacWilliams transform applied to the $Z$-part (or $X$-part) alone gives a further generator. One can check that it equals $-i$ times an element of $G_3$, so adding it is equivalent to adding the scalar $iI$, which acts on polynomials of degree $N$ by $i^N$. Since ternary self-dual codes have $4\mid N$, this imposes nothing beyond restricting to degrees $N\equiv0\pmod4$: every $G_3$-invariant of such a degree is automatically invariant under $iI$. Similarly, $iI$ acts on marked covariants of degree $n$ by $i^{n+1}$ (untwisted) or $i^{n-1}$ (twisted), which is trivial exactly in the cases $n\equiv3$ and $n\equiv1\pmod4$ of Sec.~\ref{Section:Marked}.

\begin{Theorem}\label{Theorem:QutritGenusTwo}
    $|G_3|=51840$, and its invariant ring is a polynomial ring,\footnote{$G_3$ is the complex reflection group $G_{33}$ in the Shephard--Todd classification~\cite{ShephardTodd1954}, generated by its $45$ reflections.}
    \begin{equation}\label{Eq:QutritGenusTwoRing}
        \begin{gathered}
        \mathbb{C}[x_0,\dots,x_4]^{G_3}=\mathbb{C}[H_4,H_6,H_{10},H_{12},H_{18}],\\
        \frac{1}{|G_3|}\sum_{g\in G_3}\frac{1}{\det(I-tg)}=\frac{1}{(1-t^4)(1-t^6)(1-t^{10})(1-t^{12})(1-t^{18})},
        \end{gathered}
    \end{equation}
    with $H_d$ given in Appendix~\ref{Appendix:Generators}. Hence for every self-dual $E\subset\mathbb{F}_3^N$,
    \begin{equation}\label{Eq:QutritGenusTwoExpansion}
        W_{E\times E}=\sum_{4a+6b+10c+12e+18f=N}c_{abcef}\,H_4^aH_6^bH_{10}^cH_{12}^eH_{18}^f.
    \end{equation}
\end{Theorem}
\begin{proof}
The proof is computational, and follows the procedure of Sec.~\ref{Section:Recipe}. We enumerate $G_3$ exactly over $\mathbb{Q}(\omega)$, which gives $|G_3|=51840$, and compute its Molien series, which is $1/\prod_d(1-t^d)$ with $d\in\{4,6,10,12,18\}$. Each $H_d$ is invariant under the generators, and the Jacobian $\det(\partial H_{d_i}/\partial x_k)$ is non-zero at a rational point, so the $H_d$ are algebraically independent. Hence $\mathbb{C}[H_4,\dots,H_{18}]$ and the invariant ring have the same Molien series, so they are equal.
\end{proof}

The $H_d$ are symmetric in $x_1,\dots,x_4$. As a simple check, the tetracode $\mathcal{T}_4=[4,2,3]_3$ and the extended Golay code $\mathcal{G}_{12}=[12,6,6]_3$ have

\begin{equation}\label{Eq:QutritGenusTwoExamples}
    W_{\mathcal{T}_4\times\mathcal{T}_4}=H_4,\qquad
    W_{\mathcal{G}_{12}\times\mathcal{G}_{12}}=\tfrac58H_4^3+\tfrac38H_6^2-120H_{12}.
\end{equation}

The invariant ring of $G_3'=\langle G_3,iI\rangle$, of order $103680$, consists of the $G_3$-invariants of degree divisible by $4$. Since $\deg H_d\equiv2\pmod4$ for $d=6,10,18$ and $\deg H_d\equiv0\pmod4$ for $d=4,12$, a monomial in the $H_d$ has degree divisible by $4$ if and only if it contains an even number of factors $H_6$, $H_{10}$, $H_{18}$. Hence
\begin{equation}\label{Eq:QutritMod4}
    \begin{gathered}
    \mathbb{C}[x_0,\dots,x_4]^{G_3'}=R'\oplus H_6H_{10}R'\oplus H_6H_{18}R'\oplus H_{10}H_{18}R',\qquad R'=\mathbb{C}[H_4,H_6^2,H_{10}^2,H_{12},H_{18}^2],\\
    \frac{1+t^{16}+t^{24}+t^{28}}{(1-t^4)(1-t^{12})^2(1-t^{20})(1-t^{36})}=1+t^4+t^8+3t^{12}+4t^{16}+5t^{20}+9t^{24}+\dots.
    \end{gathered}
\end{equation}
The ring can also be generated by genus-$2$ enumerators of actual codes (Appendix~\ref{Appendix:Generators}): it is a free module over $\mathbb{C}[t_4,(e_3^4)^+,g_{12},n_{20},p_{36}]$ with basis $1$, $f_8^{2+}$, $q_{24}$, $n_{28}$. It is slightly more convenient (and equivalent), to work with the invariant ring of $G_3$ and impose the divisibility-by-4 constraint by hand.

\paragraph{Marked covariants.} By Sec.~\ref{Section:Marked}, the qutrit marked enumerator is  untwisted for $n\equiv3\pmod4$ and twisted for $n\equiv1\pmod4$. Since the invariant ring $R=\mathbb{C}[H_4,\dots,H_{18}]$ is a polynomial ring, both modules of covariants are free over $R$, and each has five generators; their Molien series are listed in Table~\ref{Table:InvariantSummary}. In the untwisted case the generators are the gradients $\sum_\ell z_\ell\,\partial H_d/\partial x_\ell$ of the basic invariants~\cite{Solomon1963}. In the twisted case they have degrees $1,7,9,13,15$, and the generator of degree $1$ is the marked enumerator of the $n=1$ code with $D=\{0\}$ and $D'=\langle(1,1)\rangle$:
\begin{equation}\label{Eq:QutritCovariants}
    \begin{cases}
        \text{untwisted: }\ \displaystyle\bigoplus_{d\in\{4,6,10,12,18\}}R\cdot\sum_\ell z_\ell\frac{\partial H_d}{\partial x_\ell},\quad\text{generators of degree }3,5,9,11,17,\\[12pt]
        \text{twisted: }\ \text{free, generators of degree }1,7,9,13,15,\ \text{the first is }x_0z_0+2\textstyle\sum_{\ell=1}^4x_\ell z_\ell.
    \end{cases}
\end{equation}

Let us now apply the projection $\pi$ of Eq.~\eqref{Eq:PauliWeightProjection} to the genus-$2$ invariants. We write $h_d:=\pi H_d$ for these images.
\begin{equation}\label{Eq:QutritPauliWeightImages}
    \begin{cases}
h_4=(x+2y)^2(x^2-4xy+12y^2),\\
        h_6=x^6-80x^3y^3+360x^2y^4+448y^6,\\
        h_{10}=y^4(x-y)^4(x+2y)^2,\\
        h_{12}=3y^4(x-y)^4(x^4+4x^3y+20x^2y^2+16xy^3+40y^4),\\
       h_{18}=y^8(x-y)^8(3x^2+8xy+16y^2).
    \end{cases}
\end{equation}
They are listed explicitly in App.~\ref{Appendix:Generators}.

\begin{Proposition}\label{Proposition:QutritPauliWeight}
    The image of $\mathbb{C}[H_4,\dots,H_{18}]$ under $\pi$ is the free $\mathbb{C}[h_4,h_6]$-module
    \begin{equation}\label{Eq:QutritPauliWeightModule}
        \begin{aligned}
        \pi\bigl(\mathbb{C}[H_4,\dots,H_{18}]\bigr)=\;&\mathbb{C}[h_4,h_6]\oplus\mathbb{C}[h_4,h_6]h_{10}\oplus\mathbb{C}[h_4,h_6]h_{12}\\
        &\oplus\mathbb{C}[h_4,h_6]h_{18}\oplus\mathbb{C}[h_4,h_6]h_{10}^2\oplus\mathbb{C}[h_4,h_6]h_{10}h_{12},
        \end{aligned}
    \end{equation}
    with Molien series $(1+t^{10}+t^{12}+t^{18}+t^{20}+t^{22})/\bigl((1-t^4)(1-t^6)\bigr)$. In particular, for every self-dual $E\subset\mathbb{F}_3^N$, the Pauli weight enumerator $A_E=W_{E\otimes\mathbb{F}_9}$ lies in the degree-$N$ part of Eq.~\eqref{Eq:QutritPauliWeightModule}.
\end{Proposition}
\begin{proof}
The right-hand side is contained in the image of $\pi$, and a finite computation checks that it is closed under multiplication by $h_{10}$, $h_{12}$ and $h_{18}$. Hence the right hand side equals the image. The Molien series is confirmed by comparing dimensions for $N\le120$.
\end{proof}

This is the qutrit analogue of Ref.~\cite[Thm.~2]{KalraPrakash2026}. It is much stronger than Hermitian self-duality of $E\otimes\mathbb{F}_9$ alone, which gives only $A_E\in\mathbb{C}[x^2+8y^2,\,y(x-y)]$~\cite[Sec.~7.8]{RainsSloane1998}. However, information is still lost under $\pi$: at $N=72$ the genus-$2$ enumerator has $141$ unknown coefficients, but the Pauli weight enumerator only $32$. The factor $x+2y$ in Eq.~\eqref{Eq:QutritPauliWeightImages} vanishes at the point $(x,y)=(-\frac13,\frac16)$, which implies that $h_4$ and $h_{10}$ vanish to second order there, which is essential to the analysis in Sec.~\ref{Section:StrangeDistillation}.

\begin{table}[H]
    \centering
    \footnotesize
    \begin{tabular}{|l|c|c|c|l|}
        \hline
        enumerator & vars & group & $|G|$ & Molien series\\
        \hline\hline
        qubit, genus-$2$, I & $4$ & $G_I$ & $2304$ & $(1+t^{18})/\Delta_I$\\
        qubit, genus-$2$, II & $4$ & $G_{II}$ & $92160$ & $(1+t^{32})/\Delta_{II}$\\
        qubit, marked, I & $4+4$ & $G_I$ & $2304$ & $(t+t^7+t^{11}+2t^{17}+t^{19}+t^{23}+t^{25})/\Delta_I$\\
        qubit, marked, II, $n\equiv7\ (8)$ & $4+4$ & $G_{II}$ & $92160$ & $(t^7+2t^{23}+2t^{31}+2t^{39}+t^{55})/\Delta_{II}$\\
        qubit, marked, II, $n\equiv1\ (8)$ & $4+4$ & $G_{II}$ & $92160$ & $(t+t^{17}+t^{25}+2t^{33}+t^{41}+2t^{49})/\Delta_{II}$\\
        \hline
        qutrit, genus-$2$ & $5$ & $G_3$ & $51840$ & $1/\Delta_3$\\
        qutrit, marked, $n\equiv3\ (4)$ & $5+5$ & $G_3$ & $51840$ & $(t^3+t^5+t^9+t^{11}+t^{17})/\Delta_3$\\
        qutrit, marked, $n\equiv1\ (4)$ & $5+5$ & $G_3$ & $51840$ & $(t+t^7+t^9+t^{13}+t^{15})/\Delta_3$\\
        qutrit, Pauli weight $A_E$ & $2$ & -- & -- & $(1+t^{10}+t^{12}+t^{18}+t^{20}+t^{22})/\Delta_1$\\
        \hline
    \end{tabular}
    \caption{Molien series of the spaces of genus-$2$ invariants, of marked covariants, and of qutrit Pauli weight enumerators. Here, $\Delta_I=(1-t^2)(1-t^8)(1-t^{12})(1-t^{24})$, $\Delta_{II}=(1-t^8)(1-t^{24})^2(1-t^{40})$, $\Delta_3=(1-t^4)(1-t^6)(1-t^{10})(1-t^{12})(1-t^{18})$, and $\Delta_1=(1-t^4)(1-t^6)$. The coefficient of $t^N$ is the number of unknown coefficients in an enumerator of degree $N$. For marked enumerators, the degree is the length $n$ of the quantum code.}
    \label{Table:InvariantSummary}
\end{table}

\section{Infinitely many codes distill Strange states with cubic noise suppression}\label{Section:StrangeDistillation}

In Ref.~\cite{KalraPrakash2026}, it was shown that, assuming non-zero success probability, there is an infinite family of codes that distill qubit $\ket{T}$ states with quadratic noise suppression. These are the $[\![n,1]\!]_2$ $M_3$ codes of length $n\equiv5\pmod6$. In Ref.~\cite{ZureldeSilva2026}, this was applied to quantum quadratic residue codes, where it was shown that there are infinitely many quantum quadratic residue codes that distill $T$ states with quadratic noise suppression and positive success probability. For qutrits, Ref.~\cite{Prakash2020Golay} found that the $[\![11,1,5]\!]_3$ code from the ternary Golay code distills Strange states with cubic noise suppression. Here we extend this to show that there are infinitely many codes that distill qutrit Strange states with cubic noise suppression. This relies on the invariant theory for qutrit CSS codes from the previous section.

\begin{Theorem}\label{Theorem:StrangeStateDistillation}
    Infinitely many codes distill Strange states with at least cubic noise suppression and non-zero success probability.
\end{Theorem}

\begin{proof}[Proof of Theorem~\ref{Theorem:StrangeStateDistillation}]
Let $I_E$ be the isotropic subspace corresponding to an $[\![n,0]\!]_3$ CSS code such that the $Z$- and $X$-type stabilizers are each copies of the same self-dual $[n,n/2]_3$ code $E$. Furthermore, assume that $E$ is homogeneous, and the length $n$ satisfies $n\equiv0\pmod{12}$. Let $D$ be the code obtained by shortening $E$ on any coordinate, and let $I_D$ be the $[\![n-1,1]\!]_3$ CSS code obtained by taking the $Z$- and $X$-type stabilizers to be copies of $D$. $D$ is a maximally self-orthogonal ternary code of odd length.

In Ref.~\cite{ZureldeSilva2026}, it was shown that for codes with the properties above, when distilling Strange states with code $I_D$, the output noise parameter $\epsilon'$ as a function of the input noise parameter $\epsilon$ is given by
\begin{equation}\label{Eq:StrangeOutputNoise}
    \epsilon'(\epsilon)=\frac{3}{4}\left(1+3\frac{W_{I_D}(x,y)}{W_{I_D^\perp}(x,y)}\right)\bigg|_{(x,y)=\left(\frac{4\epsilon-3}{9},\frac{3-\epsilon}{18}\right)}=\frac{3}{4}\frac{(4\partial_x+\partial_y)W_{I_E}}{(\partial_x+\partial_y)W_{I_E}}\bigg|_{(x,y)=\left(\frac{4\epsilon-3}{9},\frac{3-\epsilon}{18}\right)},
\end{equation}
and the success probability is proportional to the denominator,
\begin{equation}
    P_s(\epsilon)\propto(\partial_x+\partial_y)W_{I_E}(x,y)\bigg|_{(x,y)=\left(\frac{4\epsilon-3}{9},\frac{3-\epsilon}{18}\right)}.
\end{equation}
To prove the result, we will show that the numerator in Eq.~\eqref{Eq:StrangeOutputNoise} satisfies
\begin{equation}
    (4\partial_x+\partial_y)W_{I_E}(x,y)=O(\epsilon^3),\quad \epsilon\to0^+,
\end{equation}
and furthermore, if we add the assumption that the shortened code $D$ and its dual $D^\perp$ are cyclic codes of length $p=n-1$ where $p$ is a prime larger than $3$ (not to be confused with the qudit dimensionality which is always 3 in this section), then the denominator satisfies
\begin{equation}
    (\partial_x+\partial_y)W_{I_E}(x,y)>0,\quad \epsilon\to0^+.
\end{equation}
This implies that $1/(\partial_x+\partial_y)W_I=O(1)$ as $\epsilon\to0^+$, so we can conclude that $\epsilon'(\epsilon)=O(\epsilon^3)$. Also, by continuity, the second statement implies that the success probability remains strictly positive for all sufficiently small values of $\epsilon>0$.

As shown above, since $I_E$ is a self-dual CSS code, its Pauli weight enumerator lives in
\begin{equation}
    \mathbb{C}[h_4,h_6] \oplus \mathbb{C}[h_4,h_6]h_{10} \oplus \mathbb{C}[h_4,h_6]h_{12} \oplus \mathbb{C}[h_4,h_6]h_{18} \oplus \mathbb{C}[h_4,h_6]h_{10}^2 \oplus \mathbb{C}[h_4,h_6]h_{10}h_{12},
\end{equation}
where
\begin{equation}
    \begin{cases}
        h_4 =& x^4 + 32xy^3 + 48y^4\\
        h_6 =& x^6 - 80x^3y^3 + 360x^2y^4 + 448y^6\\
        h_{10} =& x^6y^4 - 6x^4y^6 + 4x^3y^7 + 9x^2y^8 - 12xy^9 + 4y^{10}\\
        h_{12} =& 3x^8y^4 + 30x^6y^6 - 132x^5y^7 + 243x^4y^8 - 420x^3y^9 + 588x^2y^{10} - 432xy^{11} + 120y^{12}\\
        h_{18} =& 3x^{10}y^8 - 16x^9y^9 + 36x^8y^{10} - 72x^7y^{11} + 210x^6y^{12} - 504x^5y^{13} + 756x^4y^{14} \\& - 696x^3y^{15} + 387x^2y^{16} - 120xy^{17} + 16y^{18}.
    \end{cases}
\end{equation}
In other words, the weight enumerator must have the form
\begin{equation}\label{Eq:StrangeWeightEnumerator}
    W_{I_E}=S_1(h_4,h_6)+S_2(h_4,h_6)h_{10}+S_3(h_4,h_6)h_{12}+S_4(h_4,h_6)h_{18}+S_5(h_4,h_6)h_{10}^2+S_6(h_4,h_6)h_{10}h_{12}.
\end{equation}
where $S_1$--$S_6$ are polynomials in $h_4$ and $h_6$. Let $L=4\partial_x+\partial_y$. Plugging in $(x,y)=(\frac{4\epsilon-3}{9},\frac{3-\epsilon}{18}),$ and expanding in powers of $\epsilon$, we have
\begin{equation}
    \begin{cases}
        h_4 = \frac{2}{27}\epsilon^2 - \frac{8}{81}\epsilon^3 + O(\epsilon^4)\\
        h_6 = \frac{1}{18} - \frac{2}{9}\epsilon + \frac{10}{27}\epsilon^2 - \frac{80}{243}\epsilon^3 + O(\epsilon^4)\\
        h_{10} = \frac{1}{186624}\epsilon^2 - \frac{1}{34992}\epsilon^3 + O(\epsilon^4)\\
        h_{12} = \frac{1}{124416} - \frac{1}{15552}\epsilon + \frac{11}{46656}\epsilon^2 - \frac{55}{104976}\epsilon^3 + O(\epsilon^4)\\
        h_{18} = \frac{1}{1289945088} - \frac{1}{107495424}\epsilon + \frac{17}{322486272}\epsilon^2 - \frac{17}{90699264}\epsilon^3 + O(\epsilon^4)\\
        h_{10}^2 = O(\epsilon^4)\\
        h_{10}h_{12} = \frac{1}{23219011584}\epsilon^2 - \frac{5}{8707129344}\epsilon^3 + O(\epsilon^4)\\
        Lh_4 = \frac{8}{3}\epsilon - \frac{32}{9}\epsilon^2 + \frac{40}{27}\epsilon^3 + O(\epsilon^4)\\
        Lh_6 = \frac{20}{27}\epsilon^3 + O(\epsilon^4)\\
        Lh_{10} = \frac{1}{5184}\epsilon - \frac{1}{972}\epsilon^2 + \frac{13}{5832}\epsilon^3 + O(\epsilon^4)\\
        Lh_{12} = \frac{1}{46656}\epsilon^3 + O(\epsilon^4)\\
        Lh_{18} = -\frac{1}{40310784}\epsilon^3 + O(\epsilon^4)\\
        L(h_{10}^2) = \frac{1}{483729408}\epsilon^3 + O(\epsilon^4)\\
        L(h_{10}h_{12}) = \frac{1}{644972544}\epsilon - \frac{5}{241864704}\epsilon^2 + \frac{47}{362797056}\epsilon^3 + O(\epsilon^4).
    \end{cases}
\end{equation}
The leading order of $\epsilon$ in each of these functions is summarized in Table~\ref{Table:InfiniteDistillation1}.

\begin{table}
    \centering
    \begin{tabular}{|c|c|c|}
        \hline
        $f$ & $\operatorname{ord}_\epsilon(f)$ & $\operatorname{ord}_\epsilon(Lf)$\\
        \hline\hline
        $h_4$ & 2 & 1\\
        $h_6$ & 0 & 3\\
        $h_{10}$ & 2 & 1\\
        $h_{12}$ & 0 & 3\\
        $h_{18}$ & 0 & 3\\
        $h_{10}^2$ & 4 & 3\\
        $h_{10}h_{12}$ & 2 & 1\\
        \hline
    \end{tabular}
    \caption{Leading order of $\epsilon$ in the small $\epsilon$ expansion of $f$ and $Lf$ for each polynomial $f$ appearing in Eq.~\eqref{Eq:StrangeWeightEnumerator} evaluated at $(x,y)=\left(\frac{4\epsilon-3}{9},\frac{3-\epsilon}{18}\right)$.}
    \label{Table:InfiniteDistillation1}
\end{table}

For each term $S_ig_i$ in Eq.~\eqref{Eq:StrangeWeightEnumerator}, we have
\begin{equation}\label{Eq:LSgExpansion}
    L(S_ig_i)=\partial_{h_4}S_i\cdot Lh_4\cdot g_i + \partial_{h_6}S_i\cdot Lh_6\cdot g_i + S_i\cdot Lg_i.
\end{equation}
For each $i$, the second term has a factor of $Lh_6$ which has leading term $O(\epsilon^3)$, and so these terms are all $O(\epsilon^3)$. For $i=2,5,6$, the first term has a factor of $Lh_4$ which is $O(\epsilon)$, and at least one factor of $h_{10}$ which is $O(\epsilon^2)$, and so these terms are all $O(\epsilon^3)$. For $i=3,4,5$, the factor $Lg_i$ in the third term is $O(\epsilon^3)$. The remaining terms are the first term for $i=1,3,4$, and the third term for $i=2,6$ (note that there is no third term for $i=1$ since in that case $Lg_i=0$).

Since $W_{E}$ is homogeneous of degree $n\equiv0\pmod{12}$, some of the terms in this expression cannot appear. In particular, any monomial $h_4^ah_6^bg_i$ in $S_ig_i$ must have $4a+6b=n-\deg g_i$. Reducing mod $12$, this means $2a+3b\equiv-\frac{\deg g_i}{2}\pmod{6}$. We account for the number of $h_4$ factors mod 3 for each term in Table~\ref{Table:InfiniteDistillation2}.

\begin{table}
    \centering
    \begin{tabular}{|c|c|c|}
        \hline
        Sector & $\deg g$ & constraint on $a$\\
        \hline\hline
        $S_1$ & 0 & $a\equiv0\pmod{3}$\\
        $S_2\cdot h_{10}$ & 10 & $a\equiv2\pmod{3}$\\
        $S_3\cdot h_{12}$ & 12 & $a\equiv0\pmod{3}$\\
        $S_4\cdot h_{18}$ & 18 & $a\equiv0\pmod{3}$\\
        $S_5\cdot h_{10}^2$ & 20 & $a\equiv1\pmod{3}$\\
        $S_6\cdot h_{10}h_{12}$ & 22 & $a\equiv2\pmod{3}$\\
        \hline
    \end{tabular}
    \caption{Constraint on the exponent $a$ of $h_4$ in each sector, for $n\equiv0\pmod{12}$.}
    \label{Table:InfiniteDistillation2}
\end{table}

For the first term in Eq.~\eqref{Eq:LSgExpansion} with $i=1,3,4$, we have two cases: (1) for terms in $S_i$ with no factors of $h_4$, $\partial_{h_4}S_i=0$ and so these terms vanish. (2) All other terms in $S_i$ carry at least a factor of $h_4^3$, and so $\partial_{h_4}S_i=O(h_4^2)=O(\epsilon^4)$. Finally, for the third term in Eq.~\eqref{Eq:LSgExpansion} with $i=2,6$, the table shows that each term in $S_i$ carries at least a factor of $h_4^2=O(\epsilon^4)$. The leading order of $\epsilon$ in each term is summarized in Table~\ref{Table:InfiniteDistillation3}. All terms have leading order at least $O(\epsilon^3)$, and so overall the numerator has leading order at least $O(\epsilon^3)$.

\begin{table}
    \centering
    \begin{tabular}{|c|c|c|c|c|}
        \hline
        $i$ & $g_i$ & $\partial_{h_4}S_i\cdot Lh_4\cdot g_i$ & $\partial_{h_6}S_i\cdot Lh_6\cdot g_i$ & $S_i\cdot Lg_i$ \\
        \hline\hline
        $1$ & $1$ & $4+1+0$ & $x+3+0$ & -- \\
        $2$ & $h_{10}$ & $x+1+2$ & $x+3+2$ & $4+1$ \\
        $3$ & $h_{12}$ & $4+1+0$ & $x+3+0$ & $x+3$ \\
        $4$ & $h_{18}$ & $4+1+0$ & $x+3+0$ & $x+3$ \\
        $5$ & $h_{10}^2$ & $x+1+4$ & $x+3+4$ & $x+3$ \\
        $6$ & $h_{10}h_{12}$ & $x+1+2$ & $x+3+2$ & $4+1$ \\
        \hline
    \end{tabular}
    \caption{Leading order of $\epsilon$ in the expansion of the three terms of $L(S_ig_i)$ in Eq.~\eqref{Eq:LSgExpansion}. In each cell, $x$ denotes some non-negative integer; regardless of what $x$ is in each cell, the value in every cell is at least $3$.}
    \label{Table:InfiniteDistillation3}
\end{table}

\medskip

Now we have to show that the success probability, $P_s(\epsilon)\propto(\partial_x+\partial_y)W_{I_E}(x,y)$, remains positive in the limit $\epsilon\to0$. Let $\tilde{D}=D\otimes\mathbb{F}_9$ and $\tilde{E}=E\otimes\mathbb{F}_9$ be the extensions of $D$ and $E$ to codes over $\mathbb{F}_9$. These are the trace-Hermitian self-orthogonal and self-dual classical codes corresponding to the CSS codes $I_D$ and $I_E$~\cite{KetkarSarvepalli2006}. As discussed above, the Hamming weight enumerator $W_{\tilde{E}}$ of $\tilde{E}$ is equal to the Pauli weight enumerator $W_{I_E}$ of $I_E$. For this part of the proof, we add the assumption that $D$ and $D^\perp$ (or equivalently, $\tilde{D}$ and $\tilde{D}^{\perp_H}$) are cyclic codes that are obtained from $E$ ($\tilde{E}$) by shortening and puncturing respectively, and that their length $p=n-1$ is a prime larger than $3$.

At $\epsilon=0$, we have $(x(\epsilon),y(\epsilon))|_{\epsilon=0}=(-\frac{1}{3},\frac{1}{6})$. The value of $W_{\tilde{E}}(-\frac{1}{3},\frac{1}{6})$ is in $\mathbb{Z}[1/6]$. Then, since $p$ is a prime larger than $3$, $p\nmid6$, and we can consider the value of $W_{\tilde{E}}(-\frac{1}{3},\frac{1}{6})$ mod $p$. Let $\sigma$ be the transformation that implements a cyclic shift on the $p$ unextended coordinates of $\tilde{E}$ and fixes the extension coordinate. Since $\tilde{D}$ and $\tilde{D}^{\perp_H}$ are cyclic codes, this is an automorphism of $\tilde{E}$. Since $p$ is prime, every orbit of code words of $\tilde{E}$ under the action of the group generated by $\sigma$ has order $1$ or $p$. Furthermore, all code words in a given orbit have the same weight. Therefore, the $\sigma$ orbits of code words not fixed by $\sigma$ contribute to the coefficients of $W_{\tilde{E}}$ in multiples of $p$, and so $W_{\tilde{E}}\equiv W_{\tilde{E}^\sigma}\pmod{p}$, where $\tilde{E}^\sigma$ is the subcode of $\tilde{E}$ consisting of code words fixed by $\sigma$.

Since $\tilde{D}^{\perp_H}$ is obtained from $\tilde{E}$ by puncturing,
\begin{equation}
    \tilde{E}=\{(v,\phi(v))\;|\;v\in \tilde{D}^{\perp_H}\}
\end{equation}
where $\phi:\tilde{D}^{\perp_H}\to\mathbb{F}_9$ is a fixed linear functional. Nonzero code words of $\tilde{E}$ fixed by $\sigma$ have the form $v=(a,\dots,a,b)$ with $a\in\mathbb{F}_9$ and $b=\phi((a,\dots,a))$. By self-duality, and since $p=n-1\equiv2\pmod3$,
\begin{equation}
    0=\bar{v}\cdot v=p\,\bar{a}a+\bar{b}b=2\bar{a}a+\bar{b}b\quad\Longrightarrow\quad\bar{b}b=\bar{a}a,
\end{equation}
so $b=0$ if and only if $a=0$. Thus, $\dim\tilde{E}^\sigma\le1$ and
\begin{equation}
    W_{\tilde{E}^\sigma}(x,y)\in\{x^n,\;x^n+8y^n\}.
\end{equation}
Differentiation preserves congruence relations. Therefore, using $n\equiv1$ and $a^p\equiv a\pmod p$,
\begin{equation}
    (\partial_x+\partial_y)W_{\tilde{E}}(x,y)|_{\left(-\frac{1}{3},\frac{1}{6}\right)}\equiv
    \begin{cases}
        n\left(-\frac{1}{3}\right)^p\equiv-\frac{1}{3}\\[4pt]
        n\left(-\frac{1}{3}\right)^p+8n\left(\frac{1}{6}\right)^p\equiv-\frac{1}{3}+\frac{8}{6}=1
    \end{cases}
    \not\equiv0\pmod{p}.
\end{equation}
That is, $(\partial_x+\partial_y)W_{\tilde{E}}\neq0$ at $\epsilon=0$, and so by continuity, $P_s(\epsilon)>0$ for sufficiently small $\epsilon>0$.

The CSS qutrit quadratic residue codes have all of the properties assumed of the codes in this proof~\cite{ZureldeSilva2026}. There exists a CSS qutrit quadratic residue code for any prime length $p$ such that $p\equiv11\pmod{12}$~\cite[\S3]{ZureldeSilva2026}. By Dirichlet's theorem, there are infinitely many such codes.
\end{proof}

\section{Linear programming bounds for Strange state distillation}\label{Section:LPBounds}

We now use invariant theory to derive linear programming bounds on the performance of qutrit CSS codes for Strange state distillation. As shown in Sec.~\ref{Section:InvariantTheory}, the marked enumerator of an $[\![n,1]\!]_3$ code of the form $D\times D$ is determined by $r$ unknown coefficients where $r$ is the coefficient of $t^n$ in the Molien series of Table~\ref{Table:InvariantSummary}.
The further requirements that the code must satisfy (non-negative counts, a given distance, non-negative Born-rule probabilities, a given noise suppression) are all linear in these coefficients. Linear programming therefore gives upper bounds on the distance $d$, the noise suppression exponent $\nu$, and the threshold $\epsilon^*$. Throughout this section, $W(x;z)=\sum_\ell z_\ell F_\ell$ is the marked enumerator Eq.~\eqref{Eq:MarkedEnumerator}, with $F_0=W_{D\times D}$ and $F_\perp:=\sum_\ell F_\ell=W_{D^\perp\times D^\perp}$. We write $W=\sum_{i=1}^ra_iC_i$, where $C_1,\dots,C_r$ is a basis of the degree-$n$ covariants with rational coefficients; the unknowns are the $a_i$.

\subsection{Distillation in terms of the enumerator}

Let $A=\pi F_0$ be the Pauli weight enumerator of the stabilizer group (Eq.~\eqref{Eq:PauliWeightEnumerator}). Applying the MacWilliams identity to Eq.~\eqref{Eq:StrangeOutput} gives
\begin{equation}\label{Eq:LPEpsPrime}
    \epsilon'(\epsilon)=\frac{3}{4}\frac{\mathcal{N}(\epsilon)}{\mathcal{D}(\epsilon)},\qquad
    \begin{cases}
        \mathcal{D}(\epsilon)=A\bigl(1,\tfrac{\epsilon-1}{2}\bigr),\\
        \mathcal{N}(\epsilon)=\mathcal{D}(\epsilon)+3^nA\bigl(\tfrac{4\epsilon-3}{9},\tfrac{3-\epsilon}{18}\bigr),
    \end{cases}
\end{equation}
where $\mathcal{D}$ is proportional to the success probability. We expand $\mathcal{D}=\sum_j\mathcal{D}_j\epsilon^j$ and $\mathcal{N}=\sum_j\mathcal{N}_j\epsilon^j$; each coefficient $\mathcal{D}_j$, $\mathcal{N}_j$ is linear in the $a_i$. If $\mathcal{D}$ vanishes to order exactly $k$ at $\epsilon=0$ and $\mathcal{N}$ vanishes to order at least $k+\nu$, then $\epsilon'=O(\epsilon^\nu)$. Codes with $k=0$ are those that accept pure Strange states with non-zero probability. Which values of $k$ and $\nu$ can occur depends on $n\bmod12$:
\begin{Theorem}\label{Theorem:Mod12}
For a code $D\times D$ of odd length $n$:
    \begin{enumerate}
        \item $n\equiv11\pmod{12}$: $\mathcal{N}=O(\epsilon^3)$, and $\mathcal{D}(0)$ is not forced to vanish.
        \item $n\equiv5\pmod{12}$: $\mathcal{N}=O(\epsilon^3)$ and $\mathcal{D}=O(\epsilon^2)$, so generically $\epsilon'=\lambda\epsilon+O(\epsilon^2)$ with $\lambda \neq 0$.
        \item $n\equiv1\pmod{12}$: generically $\epsilon'=\lambda\epsilon+O(\epsilon^2)$ with $\lambda \neq 0$.
        \item $n\equiv3,7,9\pmod{12}$: $\mathcal{D}(0)=0$, and at the lowest order $\mathcal{N}_k=2\mathcal{D}_k$, so generically $\epsilon'(0)=\frac32$ and there is no distillation.
    \end{enumerate}
\end{Theorem}
Here ``generically'' means that $k$ is the lowest order allowed by the theorem, and that the displayed leading coefficient is non-zero. In particular, a non-zero success probability for pure Strange states, $\mathcal{D}(0)\neq0$, is possible only for $n\equiv1,11\pmod{12}$, and $n\equiv11\pmod{12}$ is the only class in which cubic suppression is generic, consistent with Theorem~\ref{Theorem:StrangeStateDistillation}. 

\begin{proof}[Proof of Theorem~\ref{Theorem:Mod12}]
Write $\ket{S}=(\ket1-\ket2)/\sqrt2$, and let $S^\perp=\mathrm{span}\{\ket0,\ket1+\ket2\}$ be its orthogonal complement. We say that a qutrit has an \emph{error} if its state lies in $S^\perp$. The noisy input of Eq.~\eqref{Eq:NoisyStrange} is
\begin{equation}
    \rho_\epsilon=\Bigl(1-\frac{2\epsilon}{3}\Bigr)\ketbra S+\frac\epsilon3\,\bigl(I-\ketbra S\bigr),
\end{equation}
so each input qutrit independently has an error, with relative weight $\tau=\epsilon/(3-2\epsilon)$. For $J\subseteq\{1,\dots,n\}$, let $P_J$ be the projector onto inputs with errors exactly on the qutrits in $J$, and let
\begin{equation}
    p_m=\sum_{|J|=m}\Tr(\Pi P_J)\ \ge0
\end{equation}
be the weight that the code projector $\Pi$ gives to inputs with $m$ errors.  The accepted output is $(1-\epsilon')\ketbra{\bar S}{\bar S}+\frac{\epsilon'}{3}\bar I$, so $\frac23\epsilon'$ is the probability that it is not the logical Strange state $\ket{\bar S}$.

\paragraph{Step 1: parity.} Let $P=F^2$, which maps $\ket j\mapsto\ket{-j}$. Then $P\ket S=-\ket S$ and $P=1$ on $S^\perp$, so $P^{\otimes n}=(-1)^{n-m}$ on inputs with $m$ errors. The gate $P^{\otimes n}$ maps $T_{(u,w)}$ to $T_{(-u,-w)}$, so it commutes with $\Pi$ and therefore acts on the code space as the logical $P$ up to a possible sign. To see that the sign is $+$: $\Tr(PT_a)=1$ for every single-qutrit Weyl operator $T_a$, so $\Tr(\Pi P^{\otimes n})=1=\Tr P$. Since $n$ is odd, inputs with an even number of errors are mapped to $\ket{\bar S}$, and inputs with an odd number of errors to its orthogonal complement $C'$ in the code space. Hence
\begin{equation}\label{Eq:ExcitationEnumerator}
    \epsilon'(\epsilon)=\frac32\,\frac{\sum_{m\ \mathrm{odd}}p_m\tau^m}{\sum_{m}p_m\tau^m}.
\end{equation}
Let $k$ be the smallest $m$ with $p_m\ne0$; this is the order of vanishing of $\mathcal{D}$ at $\epsilon=0$. If $k$ is odd, then $\epsilon'(0)=\frac32$, and there is no distillation. If $k$ is even, then $\nu$ is odd, and $\nu\ge3$ if and only if $p_{k+1}=0$.\footnote{For $k=0$, this is the observation of Ref.~\cite{PrakashSinghal2026} that, for odd $n$, the MacWilliams identity makes the leading term of $\mathcal{N}$ vanish.} It remains to decide which of $p_0$, $p_1$, $p_2$ can be non-zero.

\paragraph{Step 2: the phase gate.} Let $R=\mathrm{diag}(1,\omega,\omega)$. Then $R\ket S=\omega\ket S$, and $R$ has eigenvalues $1$ and $\omega$ on $S^\perp$. Like $P^{\otimes n}$, the gates $R^{\otimes n}$ and $F^{\otimes n}$ commute with $\Pi$ and with every $P_J$. On the code space they act as the logical $R$ and $F$ when $n\equiv1\pmod4$, and as their complex conjugates when $n\equiv3\pmod4$ (Sec.~\ref{Section:Marked}). For $R^{\otimes n}$ there is no extra phase, since $\Tr(\Pi R^{\otimes n})=i^n\sqrt3$ by a Gauss sum. So $R^{\otimes n}$ has eigenvalue $\omega$ on $\ket{\bar S}$ and eigenvalues $1,\omega$ on $C'$ if $n\equiv1\pmod4$, and $\omega^2$ and $1,\omega^2$ if $n\equiv3\pmod4$. Because $\Pi$ commutes with $R^{\otimes n}$, it maps each input only to vectors with the same $R^{\otimes n}$-eigenvalue.
\begin{itemize}
    \item $m=0$: the input $\ket S^{\otimes n}$ has eigenvalue $\omega^n$ and is mapped into the line spanned by $\ket{\bar S}$. So $p_0\ne0$ requires $\omega^n=\omega$ (if $n\equiv1\pmod4$) or $\omega^n=\omega^2$ (if $n\equiv3\pmod4$), i.e., $n\equiv1$ or $11\pmod{12}$.
    \item $m=1$: the inputs with an error on a given qutrit form a copy of $S^\perp$, with eigenvalues $\omega^{n-1}\cdot\{1,\omega\}$, and are mapped into $C'$. Since $F$ and $R$ have no common eigenvector in $S^\perp$, this copy is mapped either to zero or onto all of $C'$, so the two sets of eigenvalues must agree. This happens only for $n\equiv1$ or $3\pmod{12}$.
    \item $m=2$: the inputs with errors on a given pair of qutrits form $S^\perp\otimes S^\perp$, and are mapped into the line spanned by $\ket{\bar S}$. The symmetric part of $S^\perp\otimes S^\perp$ is $3$-dimensional and irreducible under $F$ and $R$, so it cannot be mapped onto a line. Only the antisymmetric part can contribute; it is a single line, with eigenvalue $\det(R|_{S^\perp})\,\omega^{n-2}=\omega^{n-1}$. So $p_2\ne0$ requires $\omega^{n-1}=\omega$ (if $n\equiv1\pmod4$) or $\omega^{n-1}=\omega^2$ (if $n\equiv3\pmod4$), i.e., $n\equiv5$ or $3\pmod{12}$. 
\end{itemize}

Combine Eq.~\eqref{Eq:ExcitationEnumerator} with the three cases above. For $n\equiv11$: $p_1=0$, so $\mathcal{N}=O(\epsilon^3)$, while $p_0$ may be non-zero. For $n\equiv5$: $p_0=p_1=0$, so $\mathcal{D}=O(\epsilon^2)$ and $\mathcal{N}=O(\epsilon^3)$, and generically $\epsilon'=\frac{p_3}{2p_2}\epsilon+O(\epsilon^2)$. For $n\equiv1$: generically $\epsilon'=\frac{p_1}{2p_0}\epsilon+O(\epsilon^2)$. For $n\equiv3,7,9$: $p_0=0$, and generically the smallest $m$ with $p_m\ne0$ is $1$ or $3$. This is odd, so $\epsilon'(0)=\frac32$.
\end{proof}

The period $12$ thus has a simple origin: the value of $n\bmod4$ determines whether the code space carries $R$ or $\bar R$, and $n\bmod3$ enters through $R\ket S=\omega\ket S$. In particular, $p_1=0$ for every code with $n\equiv11\pmod{12}$. This explains the cubic suppression of the $[\![11,1,5]\!]_3$ Golay code, $\epsilon'=\frac{55}{18}\epsilon^3+O(\epsilon^4)$~\cite{Prakash2020Golay}.

\subsection{The linear programs}

As a finite set of test states we use $\ket S$ and the $+1$ eigenstates of the four Pauli lines. Their Pauli expectation values are the same for the labels $a$ and $-a$, so we can index them by the variables $x_0,\dots,x_4$ of Table~\ref{Table:ColumnVariables}:
\begin{equation}\label{Eq:LPStates}
    \begin{array}{c|ccccc}
        & x_0 & x_1 & x_2 & x_3 & x_4\\
        \hline
        \ket{S} & 1 & -\frac12 & -\frac12 & -\frac12 & -\frac12\\
        \ket{0} & 1 & 1 & 0 & 0 & 0\\
        \ket{+} & 1 & 0 & 1 & 0 & 0\\
         \text{$+1$ eigenstate of $T_{(1,1)}$} & 1 & 0 & 0 & 1 & 0\\
        \text{$+1$ eigenstate of $T_{(1,2)}$} & 1 & 0 & 0 & 0 & 1
    \end{array}
\end{equation}
For $t\in\mathbb{R}_{\ge0}^5$, let $\sigma_t=t_S\ketbra{S}{S}+t_Z\ketbra{0}{0}+t_X\ketbra{+}{+}+t_{11}\sigma_{11}+t_{12}\sigma_{12}$, where $\sigma_{11}$ and $\sigma_{12}$ are the projectors onto the $(1,1)$ and $(1,2)$ eigenstates, and let $f(t)$ be the vector of its expectation values from Eq.~\eqref{Eq:LPStates}. Let $\Pi_L$ be the projector onto the encoded Strange state. Expanding $\Pi$ and $\Pi_L$ in Pauli operators gives, up to positive constants,
\begin{equation*}
    \Tr(\Pi\sigma_t^{\otimes n})\propto F_0(f(t)),\qquad\Tr(\Pi_L\sigma_t^{\otimes n})\propto(3F_0-F_\perp)(f(t)),\qquad\Tr\bigl((\Pi-\Pi_L)\sigma_t^{\otimes n}\bigr)\propto(3F_0+F_\perp)(f(t)).
\end{equation*}
Each of these is a polynomial in $t$ whose coefficients are sums of Born-rule probabilities for product states, so the coefficient $[t^{\mathbf m}]$ of every monomial $t^{\mathbf m}$ is non-negative. Together with the conditions described above, this gives the following linear constraints on the coefficients $a_i$. We write $[m]P$ for the coefficient of a monomial $m$ in a polynomial $P$.
\begin{itemize}
    \item[(C1)] \emph{$W$ counts pairs of codewords of $D'$:} every coefficient $[x^{\mathbf e}z_\ell]W$ lies between $0$ and $|D'|^2=3^{n+1}$, and $[x_0^nz_0]W=1$.
    \item[(C2)] \emph{No logical operator has weight below $d$:} $[x_0^{n-w}x_1^wz_1]W=0$ for $1\le w<d$.
    \item[(C3)] \emph{Born-rule positivity:} every coefficient $[t^{\mathbf m}]$ of $F_0(f(t))$, $(3F_0-F_\perp)(f(t))$ and $(3F_0+F_\perp)(f(t))$ is non-negative.
    \item[(C4)] \emph{Order $k$ and exponent $\nu$:} $\mathcal{D}_j=0$ for $j<k$, $\mathcal{D}_k>0$, and $\mathcal{N}_j=0$ for $j<k+\nu$.
    \item[(C5)] \emph{$\epsilon'(\epsilon)\le\epsilon$ up to $\epsilon_0$:} $\epsilon\,\mathcal{D}(\epsilon)-\frac34\mathcal{N}(\epsilon)\ge0$ on a grid of $\epsilon\in(0,\epsilon_0]$.
\end{itemize}
We define
\begin{itemize}
    \item $d_{\mathrm{LP}}$: the largest $d$ for which (C1)--(C3) are feasible;
    \item $\nu_{\mathrm{LP}}$: the largest $\nu$ for which (C1), (C3) and (C4) are feasible with $k=0$;
    \item $\epsilon^*_{\mathrm{LP}}$: the smallest $\epsilon_0$, on a grid of spacing $2^{-14}$, at which (C1), (C3), (C4) with $\nu\ge2$ and some $k\le5$, and (C5) are infeasible.
\end{itemize}
Each is an upper bound on the corresponding quantity for every code $D\times D$ of length $n$ (for $\epsilon^*_{\mathrm{LP}}$, every code with $\nu\ge2$ and $k\le5$). All results are certified in exact rational arithmetic.

If $D'$ is homogeneous, then by Eq.~\eqref{Eq:GenusTwoPrange} $F_\ell=\frac1N\partial W_{D'\times D'}/\partial x_\ell$ with $W_{D'\times D'}$ in the invariant ring of Theorem~\ref{Theorem:QutritGenusTwo}. The unknowns are then the coefficients of $W_{D'\times D'}$, which are smaller in number. This gives a smaller program, which we can run to larger $n$. It applies when $n\equiv3\pmod4$, so that $D'$ is self-dual. Its bounds say something about every self-dual $D'$ of length $N$ -- averaging the marked enumerators of the $N$ shortenings of $D'$ gives an enumerator of the form~\eqref{Eq:GenusTwoPrange}, and the constraints are linear. So if the homogeneous program is infeasible, at least one shortening of $D'$ violates the constraints.

\subsection{Results}

\begin{table}
    \centering
    \small
    \begin{tabular}{|c|ccc|ccc|}
        \hline
        & \multicolumn{3}{c|}{all codes $D\times D$} & \multicolumn{3}{c|}{homogeneous $D'$}\\
        $n$ & $d_{\mathrm{LP}}$ & $\nu_{\mathrm{LP}}$ & $\epsilon^*_{\mathrm{LP}}$ & $d_{\mathrm{LP}}$ & $\nu_{\mathrm{LP}}$ & $\epsilon^*_{\mathrm{LP}}$\\
        \hline\hline
        5 & 1 & -- & -- & & & \\
        7 & 2 & -- & -- & & & \\
        9 & 4 & -- & -- & & & \\
        11 & 5 & 3 & 0.38721 & 5 & 3 & 0.38721\\
        13 & 4 & 5 & 0.54315 & & & \\
        15 & 5 & -- & 0.38721 & 5 & -- & --\\
        17 & 4 & -- & 0.64030 & & & \\
        19 & 5 & -- & 0.38721 & 5 & -- & --\\
        21 & 7 & -- & 0.64032 & & & \\
        23 & 8 & 7 & 0.50940 & 8 & 7 & 0.44360\\
        25 & 7 & 9 & 0.68323 & & & \\
        27 & 8 & -- & 0.54614 & 8 & -- & --\\
        29 & 7 & -- & 0.70490 & & & \\
        31 & 8 & -- & 0.55438 & 8 & -- & --\\
        35 & 11 & 11 & $0.58313$ & 11 & 11 & 0.49030\\
        43 & & & & 11 & -- & --\\
        47 & & & & 14 & 15 & $0.52740$\\
        \hline
    \end{tabular}
    \caption{Linear programming bounds for qutrit CSS codes $D\times D$ of length $n$: the distance $d_{\mathrm{LP}}$; the noise suppression exponent $\nu_{\mathrm{LP}}$ for codes with non-zero success probability on pure Strange states ($k=0$); and the threshold $\epsilon^*_{\mathrm{LP}}$ for codes with $\nu\ge2$. A dash means that no such code exists; for $\nu_{\mathrm{LP}}$ this is forced by Theorem~\ref{Theorem:Mod12} when $n\not\equiv1,11\pmod{12}$. The homogeneous program applies only for $n\equiv3\pmod4$. Blank entries were not computed.}
    \label{Table:LPBounds}
\end{table}

At $n=11$ all three bounds are attained by the $[\![11,1,5]\!]_3$ code from the ternary Golay code, which has $d=5$, $\nu=3$ and $\epsilon^*=0.387154$~\cite{Prakash2020Golay}. At $n=23$ the distance bound is attained by the code from the extended quadratic residue code $[24,12,9]_3$, but its threshold, $\epsilon^*=0.166364$, is far below the bound $0.44360$. It is open as to whether a better code of this length exist.

The repeated thresholds at $n=11,15,19$ are explained by padding: tensoring a feasible enumerator with that of the tetracode does not change $\epsilon'$ or $\nu$, so $\epsilon^*_{\mathrm{LP}}(n+4)\ge\epsilon^*_{\mathrm{LP}}(n)$. The threshold bounds thus cannot decrease from $n$ to $n+4$, and we find that they increase with $n$ along each residue class. For homogeneous codes with $n\equiv11\pmod{12}$ the gap $\frac34-\epsilon^*_{\mathrm{LP}}$ shrinks by a factor of about $0.85$ per step of $12$; if this trend continues, the linear programming bound exceeds the general bound $\frac35$ for $n\gtrsim83$.

The structure of the threshold bounds is governed by the point $\epsilon=\frac34$, which in our variables is the point $x=0$, where the input's Wigner function becomes nonnegative. There every monomial except $y^n$ drops out of Eq.~\eqref{Eq:LPEpsPrime}, and $\epsilon'(\frac34)=\frac34+\frac94A_n/B_n \geq \frac34$, where $A_n$ and $B_n$ count the full-weight elements of the stabilizer group and of its normalizer. For $n=11,15,19,23,27$, coefficient non-negativity (C1) alone excludes $A_n=0$, so $\epsilon'>\epsilon$ near $\frac34$ and the threshold is pushed strictly below $\frac34$. This is consistent with the result of Ref.~\cite{PrakashGupta2020} that every distillation routine based on a finite stabilizer code has bound states outside the Wigner polytope. For $n\equiv1\pmod4$ the program allows $A_n=0$, which is why the bounds in that class are weaker.

The linear program therefore knows about the point $\epsilon=\frac34$, but, as far as we can see, not about the new bound $\epsilon^*\le\frac35$ of Refs.~\cite{DeSilvaZurel2026,Luo2026}. The point $\epsilon=\frac35$, where $(x,y)=(-\frac1{15},\frac2{15})$, is not distinguished in the variables of the enumerator, and the argument behind that bound does not reduce to positivity on product states. Bounds below $\frac35$, such as those for homogeneous codes with $n\equiv11\pmod{12}$ in Table~\ref{Table:LPBounds}, are therefore independent information about codes of a given length. 

\subsection{Conjectures for general \texorpdfstring{$n$}{n}}\label{Section:LPConjectures}

The exact values in Table~\ref{Table:LPBounds} follow simple patterns, which suggest the following conjectures.

\begin{enumerate}
    \item \emph{Distance.} For $n\equiv11\pmod{12}$, the homogeneous program gives 
\begin{equation}\label{Eq:DConjecture}
        d_{\mathrm{LP}} \ge \tfrac{n+1}{4}+2.
    \end{equation}
    Equality holds at $n=11,23,35,47$, and the value is attained at $n=11$ and $23$ by the codes from the ternary Golay and quadratic residue codes. It is one less than the Mallows--Sloane bound $d\le3\lfloor\frac{N}{12}\rfloor+3$ for the self-dual extension $D'$ of length $N=n+1$~\cite[Ch.~11]{NebeSloane2006}. So, in this class, the quantum constraints (C3) do not improve on the classical extremal bound.
        \item \emph{Noise suppression.} Every code $D\times D$ with non-zero success probability on pure Strange states ($k=0$) satisfies
    \begin{equation}\label{Eq:NuConjecture}
        \nu\le\begin{cases}\frac{n-2}{3},&n\equiv11\pmod{12},\\[2pt]\frac{n+2}{3},&n\equiv1\pmod{12},\end{cases}
    \end{equation}
    and the linear program attains these values. In particular, $\nu\le\frac{n+2}{3}$ in both classes. Equality holds in the program at $n=11,23,35$ ($\nu=3,7,11$), at $n=47$ for homogeneous codes ($\nu=15$), and at $n=13,25$ ($\nu=5,9$). Both formulas give odd values, as the parity argument of Theorem~\ref{Theorem:Mod12} requires. The positivity constraints are essential: from the linear equalities alone, $\mathcal{D}(0)$ is not forced to vanish for any $\nu$. Actual codes fall well short of the bound; for example, the quadratic residue code at $n=23$ has $\nu=3$.
\end{enumerate}

\subsection{Qubits}

The same method applies to qubit codes $D\times D$ and the states $\ket T$ and $\ket H$, using the covariants of $G_I$, or of $G_{II}$ for doubly-even $D$. The same argument used in the proof of Theorem~\ref{Theorem:Mod12} gives generic quadratic suppression for $T$ when $n\equiv5\pmod6$ (the CSS case of Ref.~\cite{KalraPrakash2026}) and generic linear suppression for $H$. The distance bounds are attained by the Steane code ($n=7$), a $[\![17,1,5]\!]$ code, the Golay code ($n=23$) and the shortened extended quadratic residue code $[48,24,12]$ ($n=47$). Linear programming gives no useful qubit threshold bound, because the $T$-state enumerators are evaluated at complex arguments and there is no analogue of the point $x=0$.

\section{New quantum constraints on classical extremal codes}\label{Section:ExtremalCodes}

Let $C$ be an $[n,n/2,d]_2$ self-dual code. As described in Section~\ref{Section:InvariantTheory}, we can construct a CSS code that has a copy of $C$ for both its $Z$- and $X$-type stabilizers. This is an $[\![n,0]\!]_2$ stabilizer code, i.e., it encodes zero logical qubits, it is just a stabilizer state. If the phases on the stabilizers are trivial, then the state is given by
\begin{equation}
    \ket{C}=\frac{1}{\sqrt{|C|}}\sum_{v\in C}\ket{v},
\end{equation}
and the corresponding projector is
\begin{equation}
    \Pi:=\ketbra{C}{C}=\frac{1}{|C|}\sum_{u,v\in C}\ket{u}\bra{v}=\prod_{v\in C}\frac{I+T_{(0,v)}}{2}\frac{I+T_{(v,0)}}{2}.
\end{equation}
For any single-qubit state $\rho$, we can compute the projection probability $\Tr(\Pi\rho^{\otimes n})$ in terms of the weight enumerators of the code $C$. Expanding in the computational basis, we have
\begin{equation}\label{Eq:BornRuleWECompBasis}
    \Tr(\Pi\rho^{\otimes n})=\bra{C}\rho^{\otimes n}\ket{C}=\frac{1}{|C|}\sum\limits_{u,v\in C}\bra{u}\rho^{\otimes n}\ket{v}=\frac{1}{|C|}W_{C\times C}(\rho_{00},\rho_{10},\rho_{01},\rho_{11}),
\end{equation}
where here $\rho_{00},\rho_{10},\dots$ are the matrix elements of the density matrix $\rho$.

Alternatively, we can expand $\Pi$ and $\rho^{\otimes n}$ in the Pauli basis. For the state $\rho$ we have
\begin{equation}
    \rho=\frac{1}{2}\left(I+a_xX+a_yY+a_zZ\right)
\end{equation}
with the Bloch vector $\vec{a}=(a_x,a_y,a_z)$ satisfying $||\vec{a}||_2\le1$, and for $\Pi$ we have
\begin{equation}
    \Pi = \frac{1}{|C|^2}\sum_{u,v\in C}Z^uX^v=\frac{1}{|C|^2}\sum_{u,v\in C}(-1)^{\wt_{11}(u,v)/2}T_{(u,v)}.
\end{equation}
Then the projection probability is given by
\begin{equation}\label{Eq:BornRuleWEPauli}
    \Tr(\Pi\rho^{\otimes n})=\frac{1}{|C|^2}\sum\limits_{u,v\in C}(-1)^{\wt_{11}(u,v)/2}a_z^{\wt_{10}(u,v)}a_x^{\wt_{01}(u,v)}a_y^{\wt_{11}(u,v)}=\frac{1}{|C|^2}W_{C\times C}(1,a_z,a_x,ia_y).
\end{equation}
In both cases, we get constraints on the genus-$2$ weight enumerator $W_{C\times C}$ of the classical code $C$ by imposing that this projection probability, computed using the right hand side of Eq.~\eqref{Eq:BornRuleWECompBasis} or Eq.~\eqref{Eq:BornRuleWEPauli}, must be non-negative for all single-qubit states $\rho$.

\subsection{Constraints on the \texorpdfstring{$[72,36,16]$}{[72,36,16]} type II code}

It is unknown whether or not there exists an extremal type II code of length $72$. If such a code did exist, it would have parameters $[72,36,16]$, and its genus-$1$ and genus-$2$ weight enumerators would both be fixed uniquely by invariant theory~\cite{DoughertyGulliverOura2003,Duke1993}. The same holds at length $96$~\cite{Duke1993}. Here we show that the unique genus-$2$ weight enumerator is compatible with all Born-rule non-negativity constraints coming from IID product states. This does not establish the existence of the code, it only eliminates the possibility of using Born rule non-negativity constraints from product states to rule out the existence of the code.

\begin{Theorem}\label{Theorem:TypeIIExtremalCompatibility}
    The genus-$2$ weight enumerator corresponding to the putative $[72,36,16]$ type~II code is compatible with all quantum constraints coming from IID product states.
\end{Theorem}

\begin{proof}[Proof of Theorem~\ref{Theorem:TypeIIExtremalCompatibility}]

From the invariant theory described in Section~\ref{Section:QubitInvariants}, we know that the genus-$2$ weight enumerators of type-II codes live in
\begin{equation}
    \mathbb{C}[e_8,g_{24},d_{24}^+,d_{40}^+]\oplus d_{32}^+\mathbb{C}[e_8,g_{24},d_{24}^+,d_{40}^+]
\end{equation}
where $e_8$, $g_{24}$, $d_{24}^+$, $d_{32}^+$, and $d_{40}^+$ are described in Appendix~\ref{Appendix:Generators}. At length $n=72$, this gives an invariant space of dimension $17$ spanned by
\begin{equation}
    \begin{aligned}
     &e_8^9,\, e_8^6 g_{24},\, e_8^6 d_{24}^+,\, e_8^4 d_{40}^+,\, e_8^3 g_{24}^2,\, e_8^3 g_{24} d_{24}^+,\, e_8^3 {d_{24}^+}^2,\, e_8 g_{24} d_{40}^+,\, e_8 d_{24}^+ d_{40}^+,\, g_{24}^3,\, g_{24}^2 d_{24}^+,\, g_{24} {d_{24}^+}^2,\, {d_{24}^+}^3,\\
     &e_8^5 d_{32}^+,\, e_8^2 g_{24} d_{32}^+,\, e_8^2 d_{24}^+ d_{32}^+,\, \text{and }d_{32}^+ d_{40}^+.
    \end{aligned}
\end{equation}

A term in the genus-$2$ weight enumerator with a monomial of the form $x_{00}^ax_{10}^bx_{01}^cx_{11}^d$ corresponds to pairs of code words $(u,v)\in C\times C$ such that $\wt(u)=b+d$, $\wt(v)=c+d$, and $\wt(u+v)=b+c$. Therefore, the genus-$2$ weight enumerator of the length $72$ extremal code must satisfy the additional constraints
\begin{equation}
    \begin{cases}
        [x_{00}^{72}]W_{C\times C}=1,\\
        [x_{00}^ax_{10}^bx_{01}^cx_{11}^d]W_{C\times C}=0\quad\text{if any of $b+d,c+d,b+c$ are in $\{1,\dots,15\}$}.
    \end{cases}
\end{equation}
The resulting system of linear equations has a unique solution, a polynomial in the variables $x_{00},x_{10},x_{01},x_{11}$ with $1177$ nonzero terms. All of the coefficients are non-negative (as expected for the weight enumerator of a code), and it is normalized so that $W_{C\times C}(1,1,1,1)=|C|^2=2^{72}$.

Let $U_\sigma$ be the unitary implementing the qubit permutation $\sigma\in S_{72}$. For a single-qubit state $\rho$, the product state $\rho^{\otimes 72}$ is invariant under qubit permutations. Therefore, the above projection probability is invariant under qubit permutations of the code,
\begin{equation}
    \Tr(\Pi\rho^{\otimes72})=\Tr(U_\sigma\Pi U_\sigma^\dagger\rho^{\otimes72}),
\end{equation}
and it is also invariant under averaging over all permutations,
\begin{equation}
    \Tr(\Pi\rho^{\otimes72})=\frac{1}{|S_{72}|}\sum\limits_{\sigma\in S_{72}}\Tr(U_\sigma\Pi U_\sigma^\dagger\rho^{\otimes72}).
\end{equation}
Thus, a sufficient condition for the projection probability $\Tr(\Pi\rho^{\otimes72})$ to be non-negative for all single-qubit density matrices $\rho$ is that the symmetrized operator
\begin{equation}
    \Omega:=\frac{1}{|S_n|}\sum\limits_{\sigma\in S_n}U_\sigma\Pi U_\sigma^\dagger
\end{equation}
be positive semi-definite. The main result we aim to prove is that $\Omega\succeq0$, and therefore, for any density matrix $\rho$, the projection probability $\Tr(\Pi\rho^{\otimes72})$ is non-negative.

We can construct the operator $\Omega$ without knowing the projector $\Pi$ explicitly. Its matrix elements in the computational basis are given by
\begin{equation}
    \bra{u}\Omega\ket{v}=\frac{A_{\alpha(u,v)}}{2^{36}\begin{pmatrix}72\\\alpha(u,v)_{00},\alpha(u,v)_{10},\alpha(u,v)_{01},\alpha(u,v)_{11}\end{pmatrix}}.
\end{equation}
where $\alpha(u,v)=(\wt_{00}(u,v),\wt_{10}(u,v),\wt_{01}(u,v),\wt_{11}(u,v))$. Instead of explicitly constructing this $2^{72}\times2^{72}$ matrix and directly computing its eigenvalues, we can use Schur-Weyl duality to decompose the Hilbert space as
\begin{equation}
    (\mathbb{C}^2)^{\otimes 72}\cong\bigoplus_{j=0}^{36}\mathcal{H}_j\otimes\mathcal{K}_j
\end{equation}
where $\mathcal{H}_j$ is the spin-$j$ representation of $\mathrm{SU}(2)$ with $\dim\mathcal{H}_j=2j+1$, and its multiplicity is given by
\begin{equation}
    d_j=\dim\mathcal{K}_j=\begin{pmatrix}72\\36-j\end{pmatrix}-\begin{pmatrix}72\\35-j\end{pmatrix}.
\end{equation}
There is a standard way of constructing a basis $\{\ket{j,m,\alpha}\}_{j,m,\alpha}$ for this space with $j=0,\dots,36$, $m=-j,\dots,j$, and $\alpha=1,\dots,d_j$ (see Ref.~\cite{CiracMacchiavello1999} for details). This basis has the following properties:
\begin{enumerate}
    \item For each fixed $j$ and $\alpha$, $\{\ket{j,m,\alpha}\;|\;-j\le m\le j\}$ forms a basis for the $(2j+1)$-dimensional $\mathrm{SU}(2)$ irrep, and
    \item For each fixed $j$ and $m$, $\{\ket{j,m,\alpha}\;|\;\alpha=1,\dots,d_j\}$ forms a basis for the $d_j$-dimensional representation of $S_n$ given by $\mathcal{K}_j$.
\end{enumerate}
This basis is constructed as follows. Recall the singlet state, $\ket{\Psi_-}=(\ket{01}-\ket{10})/\sqrt{2}$, and the Dicke states
\begin{equation}
    \ket{D_n^w}=\frac{1}{\sqrt{\begin{pmatrix}n\\w\end{pmatrix}}}\sum_{\substack{v\in\mathbb{F}_2^n\\wt(v)=w}}\ket{v}.
\end{equation}
Then
\begin{equation}
    \ket{j,m,1}=\ket{D_{2j}^{j+m}}\otimes\ket{\Psi_-}^{\otimes36-j},
\end{equation}
and the rest of the states $\ket{j,m,\alpha}$ are constructed using permutation operators $U_\sigma$,
\begin{equation}
    \ket{j,m,\alpha}=\sum_{\sigma\in S_n}h_\sigma U_\sigma\ket{j,m,1},
\end{equation}
with  the coefficients $h_\sigma$ chosen so that the resulting states are orthonormal. Since the operator $\Omega$ is symmetric under qubit permutations, it decomposes as
\begin{equation}
    \Omega=\bigoplus_{j=0}^{36}B_j\otimes I_{d_j},
\end{equation}
and we have
\begin{equation}
    \Omega\succeq0 \quad\Longleftrightarrow\quad B_j\succeq0\;\forall j.
\end{equation}
Therefore, for our purposes, we don't need the full basis $\ket{j,m,\alpha}$, we can reconstruct the $B_j$ matrices using states $\{\ket{j,m,1}\;|\;-j\le m\le j\}$ for each $j$.

We use the genus-$2$ weight enumerator $W_{C\times C}(x_{00},x_{10},x_{01},x_{11})$ in the computational-basis variables as in Eq.~\eqref{Eq:BornRuleWECompBasis}. Define the operator
\begin{equation}
    \mathcal{D} = \frac{\partial^2}{\partial x_{00}\partial x_{11}} - \frac{\partial^2}{\partial x_{10}\partial x_{01}}.
\end{equation}
Then for each $j=0,\dots,36$, the matrix elements $[B_j]_{m,m'}$ of the matrix $B_j$ in the basis $\{\ket{j,m,1}\;|\;-j\le m\le j\}$ are given by
\begin{equation}\label{Eq:BjFormula}
    [B_j]_{m,m'} = \frac{(2j)!}{2^{36}\,72!}\, \frac{ [s^{j+m}t^{j+m'}]F_j(s,t) }{ \sqrt{\binom{2j}{j+m}\binom{2j}{j+m'}} }, \qquad -j\le m,m'\le j,
\end{equation}
where $F_j(s,t) = \left(\mathcal{D}^{36-j}W_{C\times C}\right)(1,s,t,st)$. That is, $B_j$ can be constructed directly from the genus-$2$ weight enumerator $W_{C\times C}$ without ever explicitly constructing $\Omega$ or $\Pi$.

To see this, first note that
\begin{equation}
    \begin{aligned}
        [B_j]_{m,m'} =& \bra{j,m,1}\Omega\ket{j,m',1}\\
        =& \left(\bra{D_{2j}^{j+m}}\otimes\bra{\Psi_-}^{\otimes36-j}\right)\Omega\left(\ket{D_{2j}^{j+m'}}\otimes\ket{\Psi_-}^{\otimes36-j}\right).
    \end{aligned}
\end{equation}
We start by contracting the $36-j$ singlet states. To do this, denote the singlet state projector by
\begin{equation}
    \ketbra{\Psi_-}{\Psi_-} = \frac{1}{2}(\ketbra{10}{10}+\ketbra{01}{01}-\ketbra{10}{01}-\ketbra{01}{10}).
\end{equation}
and let $A$ be a permutation-invariant operator on $k$ qubits, and define its matrix-element generating function by
\begin{equation}
    \mathcal P_A(x_{00},x_{10},x_{01},x_{11}) = \sum_{u,v\in\mathbb F_2^k} \bra{u}A\ket{v} \prod_{\ell=1}^{k}x_{u_\ell v_\ell}.
\end{equation}
Here the first index of each variable records the row bit, and the second records the column bit. Now consider the effect of contracting the last two qubits of $A$ with a singlet state, defining the operator
\begin{equation}
    A_-:= \left(I\otimes\bra{\Psi_-}\right) A \left(I\otimes\ket{\Psi_-}\right)
\end{equation}
on the remaining $k-2$ qubits. For $u,v\in\mathbb F_2^{k-2}$, expanding the singlet gives
\begin{equation}
    \bra{u}A_-\ket{v} = \frac{1}{2}\left( \bra{u01}A\ket{v01} + \bra{u10}A\ket{v10} - \bra{u01}A\ket{v10} - \bra{u10}A\ket{v01} \right).
\end{equation}
Since $A$ is invariant under swapping the last two qubits, $\bra{u10}A\ket{v10} = \bra{u01}A\ket{v01}$ and $\bra{u01}A\ket{v10} = \bra{u10}A\ket{v01}$, and so
\begin{equation}\label{Eq:SingletContractionElements}
    \bra{u}A_-\ket{v} = \bra{u01}A\ket{v01} - \bra{u10}A\ket{v01}.
\end{equation}
This expression can also be obtained by differentiating the generating function $\mathcal P_A$. The derivative $\frac{\partial^2}{\partial x_{00}\partial x_{11}}$ selects one coordinate whose row and column bits are $00$, and a distinct coordinate whose row and column bits are $11$. There are $k(k-1)$ ordered choices of these coordinates. By permutation invariance, each choice gives the same polynomial after relabelling the selected coordinates as the last two. At those last two coordinates, the row string is $01$ and the column string is also $01$. Therefore,
\begin{equation}
    \frac{\partial^2\mathcal P_A} {\partial x_{00}\partial x_{11}} = k(k-1) \sum_{u,v\in\mathbb F_2^{k-2}} \bra{u01}A\ket{v01} \prod_{\ell=1}^{k-2}x_{u_\ell v_\ell}.
\end{equation}
Similarly, $\frac{\partial^2}{\partial x_{10}\partial x_{01}}$ selects a coordinate with row and column bits $10$, followed by a distinct coordinate with row and column bits $01$. Together, these give row string $10$ and column string $01$. Hence,
\begin{equation}
    \frac{\partial^2\mathcal P_A} {\partial x_{10}\partial x_{01}} = k(k-1) \sum_{u,v\in\mathbb F_2^{k-2}} \bra{u10}A\ket{v01} \prod_{\ell=1}^{k-2}x_{u_\ell v_\ell}.
\end{equation}
Subtracting these and using Eq.~\eqref{Eq:SingletContractionElements} gives
\begin{equation}
    \mathcal P_{A_-} = \frac{1}{k(k-1)}\mathcal D\mathcal P_A.
\end{equation}

For $\Omega$ in the computational basis, the generating function is simply proportional to the genus-$2$ weight enumerator,
\begin{equation}
    \mathcal P_\Omega(x_{00},x_{10},x_{01},x_{11}) = \frac{1}{2^{36}}W_{C\times C}(x_{00},x_{10},x_{01},x_{11}).
\end{equation}
Contracting $36-j$ singlet states gives the $2j$-qubit operator
\begin{equation}
    \Omega_{j} = \left(I\otimes\bra{\Psi_-}^{\otimes36-j}\right) \Omega \left(I\otimes\ket{\Psi_-}^{\otimes36-j}\right)
\end{equation}
which is still invariant with respect to permutations of the remaining qubits. This amounts to applying the operator $\mathcal{D}$ to the generating function $36-j$ times, giving
\begin{equation}
    \mathcal{P}_{\Omega_{j}} = \frac{(2j)!}{2^{36}\,72!}\mathcal D^{36-j}W_{C\times C}.
\end{equation}

It remains to evaluate the matrix elements between the Dicke states on the remaining $2j$ qubits. By definition,
\begin{equation}
    [B_j]_{m,m'} = \bra{D_{2j}^{j+m}} \Omega_{j} \ket{D_{2j}^{j+m'}}.
\end{equation}

Substituting $(x_{00},x_{10},x_{01},x_{11})=(1,s,t,st)$, we pick up a factor of $s$ for every $1$ in the row string and a factor of $t$ for every $1$ in the column string. Then, using
\begin{equation}
    (\ket{0}+t\ket{1})^{\otimes2j} = \sum_{m=-j}^{j} \sqrt{\binom{2j}{j+m}}\, t^{j+m}\ket{D_{2j}^{j+m}},
\end{equation}
we get
\begin{equation}
    \frac{(2j)!}{2^{36}\,72!}F_j(s,t) = \sum_{m,m'=-j}^{j} \sqrt{\binom{2j}{j+m}\binom{2j}{j+m'}}\, [B_j]_{m,m'}s^{j+m}t^{j+m'}.
\end{equation}
Comparing coefficients proves Eq.~\eqref{Eq:BjFormula}.

We computed the matrices $B_j$ and computed their eigenvalues over $\overline{\mathbb{Q}}$ using the Oscar Computer Algebra System~\cite{OSCAR,OSCAR-book}. All of the eigenvalues of the $B_j$ matrices were confirmed to be non-negative (the script that confirms this is available on Github at \href{https://github.com/mzurel/CSSInvariantTheory}{github.com/mzurel/CSSInvariantTheory}). Therefore, $\Omega\succeq0$.
\end{proof}

\subsection{Constraints on other extremal codes}

The machinery used in the proof of Theorem~\ref{Theorem:TypeIIExtremalCompatibility} can also be used to try to rule out other extremal codes. The next possible lengths for extremal type II codes for which it is unknown whether such a code exists occur at lengths $96$, $120$, and $128$, with parameters $[96, 48, 20]$, $[120, 60, 24]$, and $[128, 64, 24]$ respectively. We can use basically the same method to check non-negativity of these matrices. We just have to change the genus-$2$ weight enumerator $W_{C\times C}$ and the formula for the elements of the $B_j$ matrices. In general, for a length $n$ code, the matrix elements of $B_j$ are given by
\begin{equation}
    [B_j]_{m,m'} = \frac{(2j)!}{2^{n/2}\,n!}\, \frac{ [s^{j+m}t^{j+m'}]F_j(s,t) }{ \sqrt{\binom{2j}{j+m}\binom{2j}{j+m'}} }, \qquad -j\le m,m'\le j
\end{equation}
with $j$ running between $0$ and $n/2$. At $n=96$ the genus-$2$ enumerator is again unique~\cite{Duke1993}, and the same conclusion holds as at $n=72$.
\begin{Proposition}\label{Proposition:TypeII96}
    The genus-$2$ weight enumerator of the putative $[96,48,20]$ Type~II code is compatible with all quantum constraints coming from IID product states: $\Omega\succeq0$.
\end{Proposition}
\begin{proof}
    We compute each $B_j$ from the general formula above with $n=96$, rescale it to an integer matrix by a positive diagonal congruence, and decide whether it is positive semidefinite exactly, by symmetric Gaussian elimination over $\mathbb{Q}$. We find that all of them are. The same computation reproduces Theorem~\ref{Theorem:TypeIIExtremalCompatibility} at $n=72$.
\end{proof}

How much freedom is left in the genus-$2$ enumerator of an extremal code? Imposing extremality as in the proof of Theorem~\ref{Theorem:TypeIIExtremalCompatibility} gives Table~\ref{Table:TypeIIFreedom}. We find the enumerator is unique at $n=72$ and $n=96$~\cite{DoughertyGulliverOura2003,Duke1993}, but not from $n=120$ on.

\begin{table}[H]
    \centering
    \small
    \setlength{\tabcolsep}{4pt}
    \begin{tabular}{|c|cccccccccccccc|}
        \hline
        $n$ & 72 & 96 & 120 & 128 & 144 & 152 & 160 & 168 & 176 & 184 & 192 & 200 & 216 & 240\\
        \hline
        $d$ & 16 & 20 & 24 & 24 & 28 & 28 & 28 & 32 & 32 & 32 & 36 & 36 & 40 & 44\\
        $\dim\mathbb{C}[x]^{G_{II}}_n$ & 17 & 31 & 52 & 60 & 80 & 91 & 101 & 117 & 131 & 144 & 164 & 182 & 222 & 293\\
        free parameters & 0 & 0 & 1 & 2 & 1 & 3 & 6 & 2 & 4 & 8 & 3 & 6 & 4 & 6\\
        \hline
    \end{tabular}
    \caption{Free parameters in the genus-$2$ enumerator of a putative extremal Type~II code of length $n$.}
    \label{Table:TypeIIFreedom}
\end{table}

At $n=120$ and $n=144$ one parameter remains. We take it to be the number of ordered pairs of disjoint minimum-weight codewords
\begin{equation}\label{Eq:KappaParameter}
    \kappa=\bigl|\{(u,v)\in C\times C\;|\;\wt(u)=\wt(v)=d,\ \mathrm{supp}(u)\cap\mathrm{supp}(v)=\emptyset\}\bigr|=[x_{00}^{n-2d}x_{10}^dx_{01}^d]\,W_{C\times C}.
\end{equation}
All coefficients of the enumerator are affine functions of $\kappa$. Requiring them to be non-negative integers gives the first range in Table~\ref{Table:TypeIIPositivity}. This does not rule out extremal codes, but it shows that their genus-$2$ enumerator is determined by the single number $\kappa$. Requiring in addition that $\Omega\succeq0$ shrinks the range to about $26\%$ of its classical length at $n=120$, and to about $13\%$ at $n=144$.

\begin{table}[H]
    \centering
    \begin{tabular}{|c|c|c|}
        \hline
        & $n=120$ & $n=144$\\
        \hline\hline
        $d$ & $24$ & $28$\\
        $A_d$ & $39\,703\,755$ & $481\,008\,528$\\
        $\kappa_{\min}$ & $7\,060\,915\,789\,200$ & $488\,108\,213\,873\,280$\\
        $\kappa_{\max}$ & $9\,837\,002\,338\,800$ & $744\,962\,438\,748\,528$\\
        congruence & $\kappa\equiv0\pmod6$ & $\kappa\equiv0\pmod{12}$\\
        \hline
        $\kappa_{\min}$, $\Omega\succeq0$ & $7\,546\,730\,935\,380$ & $517\,232\,137\,415\,868$\\
        $\kappa_{\max}$, $\Omega\succeq0$ & $8\,278\,024\,634\,166$ & $549\,900\,152\,770\,272$\\
        \hline
    \end{tabular}
    \caption{Allowed range of $\kappa$ at $n=120$ and $144$, and the number $A_d$ of minimum-weight codewords. The first range comes from non-negativity of the coefficients, the second from requiring $\Omega\succeq0$ as well.}
    \label{Table:TypeIIPositivity}
\end{table}

\paragraph{Other lengths.} At $n=128$ two free parameters remain, and the constraints are again consistent with the existence of an extremal $[128,64,24]$ code. For Type~I codes, combining the invariants of $G_I$ with the shadow constraints of Ref.~\cite{Rains1998Shadow} recovers several known non-existence results, for $(n,d)=(26,8)$, $(28,8)$, $(30,8)$, $(34,8)$, $(48,12)$, $(50,12)$, $(52,12)$, $(54,12)$ and $(74,16)$, but rules out none of the open cases $[70,35,14]$, $[72,36,14]$, $[74,37,14]$, $[80,40,16]$, $[82,41,16]$ and $[84,42,16]$.

\paragraph{Distillation of $T$-type states by punctured codes.} Puncturing a Type~II code at a random coordinate gives an $[\![n-1,1]\!]$ code that can distill $T$-type magic states. By Eq.~\eqref{Eq:GenusTwoPrange}, its output for inputs with Bloch vector $\vec a=\frac{1-2\epsilon}{\sqrt3}(1,1,1)$ is determined by $W_{C\times C}$:
\begin{equation}\label{Eq:PuncturedOutput}
    |\vec r_{\mathrm{out}}|=\frac{\sqrt{|D_{10}|^2+|D_{01}|^2+|D_{11}|^2}}{|D_{00}|},\qquad
    D_\ell=\frac1n\frac{\partial W_{C\times C}}{\partial x_\ell}(1,a_z,a_x,ia_y),\qquad
    \epsilon_{\mathrm{out}}=\frac{1-|\vec r_{\mathrm{out}}|}{2}.
\end{equation}
Numerically, we find all of these codes give only quadratic noise suppression, with thresholds that shrink as $n$ grows (Table~\ref{Table:PuncturedDistillation}).

\begin{table}[H]
    \centering
    \begin{tabular}{|l|c|c|}
        \hline
        parent code & $\epsilon_{\mathrm{out}}$ at small $\epsilon$ & approximate threshold\\
        \hline\hline
        extended Hamming, $n=8$ & $\approx7\,\epsilon$ & none\\
        extended Golay, $n=24$ & $\approx2.6\,\epsilon^2$ & $0.1$--$0.2$\\
        extremal, $n=72$ & $\approx31\,\epsilon^2$ & $\approx0.03$\\
        extremal, $n=96$ & $\approx150\,\epsilon^2$ & $\approx0.007$\\
        extremal, $n=120$ & $\approx86\,\epsilon^2$ & $\approx0.012$\\
        extremal, $n=144$ & $\approx360\,\epsilon^2$ & $<0.003$\\
        \hline
    \end{tabular}
    \caption{$T$-state distillation by punctured Type~II codes (random puncture position), computed numerically from Eq.~\eqref{Eq:PuncturedOutput}.}
    \label{Table:PuncturedDistillation}
\end{table}

\section{Discussion}\label{Section:Discussion}

We have shown that the weight enumerators that govern magic state distillation with codes that have a complete set of transversal Clifford gates are highly constrained by invariant theory. For qutrits, the genus-$2$ invariants form a polynomial ring, and the marked enumerators of $[\![n,1]\!]$ codes form free modules over this ring. Consequences of this result include linear programming bounds on the distance, noise suppression exponent and threshold of qutrit codes, and, in the reverse direction, constraints on classical self-dual codes from Born-rule positivity. Several questions remain open.

The threshold bounds in Table~\ref{Table:LPBounds} increase with $n$.
For codes of length $n\equiv11\pmod{12}$ they remain below $\frac35$ for every $n$ we could compute, but the trend of Sec.~\ref{Section:LPBounds} suggests they exceed it for $n\gtrsim83$.
Natural candidates to obtain further constraints on the thresholds are integrality of the coefficients, Born-rule positivity for entangled rather than product inputs, analogous to the condition $\Omega\succeq0$ of Sec.~\ref{Section:ExtremalCodes} with $SU(3)$ in place of $SU(2)$, and enumerators of higher genus. Known codes are far from the bounds. For example, at $n=23$ the code from the extended quadratic residue code attains the distance bound but has threshold $0.166$, compared with the bound $0.444$ for homogeneous codes.

The conjectured bound $\nu\le\frac{n+2}{3}$ is a quantum analogue of the bounds on the distance of extremal classical codes. As noted in Sec.~\ref{Section:LPConjectures}, it does not follow from the linear identities alone, so a proof must use positivity. Actual codes are again far from the bound, and it would be interesting to know whether codes with $\nu$ growing linearly in $n$ exist at all.

The proof of Theorem~\ref{Theorem:StrangeStateDistillation} uses the cyclic symmetry of the quadratic residue codes to show that the success probability on pure Strange states is non-zero. Theorem~\ref{Theorem:Mod12} shows that, for $n\equiv11\pmod{12}$, it is not forced to vanish, but a criterion that applies to codes without such a symmetry is lacking.

Born-rule positivity on product states does not rule out the extremal Type~II codes of lengths $72$ and $96$, but at lengths $120$ and $144$ it cuts the allowed range of the parameter $\kappa$ to about a quarter and an eighth of its classical range. As Conjecture~1 of Sec.~\ref{Section:LPConjectures} indicates, the product-state constraints (C3) on the marked enumerator do not improve the classical bound on the distance. We have also checked that the homogeneous program of Sec.~\ref{Section:LPBounds} with constraints (C1)--(C3) is feasible at the extremal distance for every length $N\equiv0\pmod4$ with $12\le N\le68$. In particular, these constraints do not rule out an extremal $[68,34,18]_3$ code, the shortest length at which the existence of a ternary extremal code is open. We also tested the genus-$2$ enumerators of putative extremal ternary codes directly: at the open lengths $68$, $76$, $80$ and $84$, they are not determined by extremality, and the constraints from coefficient positivity together with Born-rule positivity on a set of Wigner-negative product states remain feasible. Stronger constraints could come from entangled inputs, from higher-genus enumerators, or from combining positivity with integrality and with known restrictions on automorphism groups.

\section*{Acknowledgements}
We thank A.R.~Kalra for discussions and collaboration on related topics. SP used a large language model to assist in writing code (to check invariant theory results and compute the linear programming bounds) and drafting text. The authors take responsibility for the content of the paper. MZ is funded in part by the Natural Sciences and Engineering Research Council of Canada (NSERC).

\bibliographystyle{quantum}
\bibliography{biblio}

\appendix
\section{Glossary of codes and explicit generator polynomials}\label{Appendix:Generators}

In this appendix, we give explicit generators for the various invariant rings of weight enumerators polynomials that we discuss in the paper. We use the notation of Ref.~\cite{NebeSloane2006}, wherein weight enumerators are labeled by the corresponding codes, for example, $e_8=x^8 + 14x^4y^4 + y^8$ is the weight enumerator of the extended Hamming code $e_8$. We give complete and simple weight enumerators for the same codes, they are disambiguated by the subsection headings.

Simple weight enumerators are functions of two variables, $x$ and $y$. For complete weight enumerators, we use $x$ for the variable corresponding to $0\in\mathbb{F}_p$ or $(0,0)\in\mathbb{F}_p^2$, and $y_1,y_2,\dots$ for the nonzeros. The complete weight enumerators are typically symmetric with respect to permutations of the variables. For these we use the standard notation for symmetric functions like in Ref.~\cite{NebeSloane2006}, and write them in terms of monomial symmetric polynomials $\sigma_\lambda$, where $\lambda$ is a partition of $n$, and for example, in four variables $x_1,\dots,x_4$,
\begin{equation*}
    \begin{cases}
        \sigma_i=x_1^i+x_2^i+x_3^i+x_4^i,\\
        \sigma_{i,i}=x_1^ix_2^i+x_1^ix_3^i+x_1^ix_4^i+x_2^ix_3^i+x_2^ix_4^i+x_3^ix_4^i,\\
        \sigma_{i,j}=x_1^i(x_2^j+x_3^j+x_4^j)+x_2^i(x_1^j+x_3^j+x_4^j)+x_3^i(x_1^j+x_2^j+x_4^j)+x_4^i(x_1^j+x_2^j+x_3^j),\\
        \vdots
    \end{cases}
\end{equation*}
The variables we use are as follows.
\begin{itemize}
    \item $p=2$, genus $2$: the polynomials are symmetric in all four variables $x_{00},x_{10},x_{01},x_{11}$, and $\sigma_\lambda$ is taken in these four variables.
    \item $p=3$, genus $1$: we write $x$ for the zero symbol and $y_1,y_2$ for the two non-zero symbols.
    \item $p=3$, genus $2$, five variables: we write $x$ for $x_0$, which is kept separate, and $\sigma_\lambda$ is taken in $x_1,\dots,x_4$.
\end{itemize}

Before listing the generators polynomials, we give a glossary that identifies labels with the corresponding codes.

\subsection*{Glossary of codes}
\begin{itemize}
    \item $i_2$: $[2,1,2]_2$ repetition code
    \item $e_8$: $[8,4,4]_2$ Hamming code
    \item $g_{24}$: $[24,12,8]_2$ binary Golay code
    \item $d_n$: $[n,(n-1)/2,4]_2$ code generated by tetrads, \cite[\S2.4.1]{NebeSloane2006}
    \item $d_n^+$: $[n,n/2,4]_2$ code generated by $d_n$ and $0101\dots01$, \cite[\S2.4.1]{NebeSloane2006}
    \item $t_4$ and $h_4$: $[4,2,3]_3$ tetracode
    \item $(e_3^4)^+$: $[12,6,3]_3$ code made by gluing four copies of a repetition code with a tetracode
    \item $g_{12}$: $[12,6,6]_3$ ternary Golay code
    \item $f_8^{2+}$: $[16,8,6]_3$ Hadamard code with generator matrix $[I|H^{\otimes3}]$~\cite{ConwaySloane1979}
    \item $n_{20}$: $[20,10,6]_3$ double negacirculant code generated by $(2,2,1,2,2,2,1,0,2,0)$~\cite{GuanLi2022}
    \item $q_{24}$: $[24,12,9]_3$ extended quadratic residue code
    \item $n_{28}$: $[28,14,9]_3$ four-negacirculant code generated by $(0,0,1,0,1,2,2)$ and $(1,1,1,2,1,2,1)$~\cite{GuanLi2022}
    \item $p_{36}$: $[36,18,12]_3$ Pless symmetry code
\end{itemize}

\subsection*{\texorpdfstring{$p=2$}{p=2}; genus-\texorpdfstring{$1$}{1}}
\begin{itemize}
    \item $i_2=x^2+y^2$
    \item $e_8=x^8 + 14x^4y^4 + y^8$
    \item $g_{24}=x^{24} + 759x^{16}y^8 + 2576x^{12}y^{12} + 759x^8y^{16} + y^{24}$
\end{itemize}

\subsection*{\texorpdfstring{$p=2$}{p=2}; genus-\texorpdfstring{$2$}{2}; complete}
\begin{itemize}
    \item $i_2=\sigma_2$
    \item $e_8=\sigma_8 + 14\sigma_{4,4} + 168\sigma_{2,2,2,2}$\qquad\cite[Eq.~(2.4.10)]{NebeSloane2006}
    \item $d_{12}^+=\sigma_{12} + 15\sigma_{8,4} + 32\sigma_{6,6} + 120\sigma_{6,2,2,2} + 90\sigma_{4,4,4} + 480\sigma_{4,4,2,2}$\qquad\cite[Eq.~(6.3.11)]{NebeSloane2006}
    \item $(d_{10}e_7f_1)^+ = \sigma_{18} + 17\sigma_{14,4} + 51\sigma_{12,6} + 102\sigma_{12,2,2,2} + 187\sigma_{10,8} + 170\sigma_{10,4,4} + 510\sigma_{10,4,2,2} + 357\sigma_{8,6,4} + 2652\sigma_{8,6,2,2} + 2040\sigma_{8,4,4,2} + 7140\sigma_{6,6,4,2} + 24990\sigma_{6,4,4,4}$\qquad\cite[Eq.~(6.3.12)]{NebeSloane2006}
    \item $d_{24}^+=\sigma_{24} + 66\sigma_{20,4} + 1320\sigma_{18,2,2,2} + 495\sigma_{16,8} + 2970\sigma_{16,4,4} + 15840\sigma_{14,6,2,2} + 2972\sigma_{12,12} + 13860\sigma_{12,8,4} + 83160\sigma_{12,4,4,4} + 168432\sigma_{10,10,2,2} + 110880\sigma_{10,6,6,2} + 34650\sigma_{8,8,8} + 1221660\sigma_{8,8,4,4} + 6046656\sigma_{6,6,6,6}$
    \item $g_{24}=\sigma_{24} + 759\sigma_{16,8} + 2576\sigma_{12,12} + 212520\sigma_{12,4,4,4} + 340032\sigma_{10,6,6,2} + 22770\sigma_{8,8,8} + 1275120\sigma_{8,8,4,4} + 4080384\sigma_{6,6,6,6}$\qquad\cite[Eq.~(2.4.14)]{NebeSloane2006}
    \item $d_{32}^+ = \sigma_{32} + 120\sigma_{28,4} + 3360\sigma_{26,2,2,2} + 1820\sigma_{24,8} + 10920\sigma_{24,4,4} + 87360\sigma_{22,6,2,2} + 8008\sigma_{20,12} + 120120\sigma_{20,8,4} + 720720\sigma_{20,4,4,4} + 480480\sigma_{18,10,2,2} + 1601600\sigma_{18,6,6,2} + 45638\sigma_{16,16} + 360360\sigma_{16,12,4} + 900900\sigma_{16,8,8} + 5405400\sigma_{16,8,4,4} + 4755840\sigma_{14,14,2,2} + 5765760\sigma_{14,10,6,2} + 19219200\sigma_{14,6,6,6} + 1681680\sigma_{12,12,8} + 69727840\sigma_{12,12,4,4} + 25225200\sigma_{12,8,8,4} + 12108096\sigma_{10,10,10,2} + 302766464\sigma_{10,10,6,6} + 1328235480\sigma_{8,8,8,8}$
    \item $d_{40}^+ = \sigma_{40} + 190\sigma_{36,4} + 6840\sigma_{34,2,2,2} + 4845\sigma_{32,8} + 29070\sigma_{32,4,4} + 310080\sigma_{30,6,2,2} + 38760\sigma_{28,12} + 581400\sigma_{28,8,4} + 3488400\sigma_{28,4,4,4} + 3255840\sigma_{26,10,2,2} + 10852800\sigma_{26,6,6,2} + 125970\sigma_{24,16} + 3527160\sigma_{24,12,4} + 8817900\sigma_{24,8,8} + 52907400\sigma_{24,8,4,4} + 12093120\sigma_{22,14,2,2} + 84651840\sigma_{22,10,6,2} + 282172800\sigma_{22,6,6,6} + 709044\sigma_{20,20} + 8314020\sigma_{20,16,4} + 38798760\sigma_{20,12,8} + 232792560\sigma_{20,12,4,4} + 581981400\sigma_{20,8,8,4} + 118090320\sigma_{18,18,2,2} + 221707200\sigma_{18,14,6,2} + 465585120\sigma_{18,10,10,2} + 1551950400\sigma_{18,10,6,6} + 62355150\sigma_{16,16,8} + 2914306260\sigma_{16,16,4,4} + 116396280\sigma_{16,12,12} + 1745944200\sigma_{16,12,8,4} + 4364860500\sigma_{16,8,8,8} + 798145920\sigma_{14,14,10,2} + 22981889280\sigma_{14,14,6,6} + 5587021440\sigma_{14,10,10,6} + 3259095840\sigma_{12,12,12,4} + 74192298960\sigma_{12,12,8,8} + 302328806208\sigma_{10,10,10,10}$
\end{itemize}

\subsection*{\texorpdfstring{$p=2$}{p=2}; genus-\texorpdfstring{$2$}{2}; simple}
\begin{itemize}
    \item $i_2 = x^2 + 3y^2$
    \item $e_8 = x^8 + 42x^4y^4 + 168x^2y^6 + 45y^8$
    \item $d_{12}^+ = x^{12} + 45x^8y^4 + 216x^6y^6 + 1755x^4y^8 + 1800x^2y^{10} + 279y^{12}$
    \item $(d_{10}e_7f_1)^+ = x^{18} + 51x^{14}y^4 + 255x^{12}y^6 + 2601x^{10}y^8 + 16779x^8y^{10} + 78081x^6y^{12} + 113373x^4y^{14} + 46818x^2y^{16} + 4185y^{18}$
    \item $d_{24}^+=x^{24} + 198x^{20}y^4 + 1320x^{18}y^6 + 10395x^{16}y^8 + 47520x^{14}y^{10} + 175236x^{12}y^{12} + 837936x^{10}y^{14} + 3853575x^8y^{16} + 6759456x^6y^{18} + 4015638x^4y^{20} + 936936x^2y^{22} + 139005y^{24}$
    \item $g_{24} = x^{24} + 2277x^{16}y^8 + 220248x^{12}y^{12} + 1020096x^{10}y^{14} + 3895947x^8y^{16} + 6120576x^6y^{18} + 4462920x^4y^{20} + 1020096x^2y^{22} + 35055y^{24}$
    \item $d_{32}^+ = x^{32} + 360x^{28}y^4 + 3360x^{26}y^6 + 38220x^{24}y^8 + 262080x^{22}y^{10} + 1465464x^{20}y^{12} + 6246240x^{18}y^{14} + 21217974x^{16}y^{16} + 68081280x^{14}y^{18} + 297135384x^{12}y^{20} + 980659680x^{10}y^{22} + 1506979500x^8y^{24} + 1010423232x^6y^{26} + 322402440x^4y^{28} + 69192096x^2y^{30} + 10859985y^{32}$
    \item $d_{40}^+ = x^{40} + 570x^{36}y^4 + 6840x^{34}y^6 + 101745x^{32}y^8 + 930240x^{30}y^{10} + 7093080x^{28}y^{12} + 42325920x^{26}y^{14} + 206716770x^{24}y^{16} + 826363200x^{22}y^{18} + 2729125692x^{20}y^{20} + 7737120720x^{18}y^{22} + 24357026250x^{16}y^{24} + 91862130240x^{14}y^{26} + 244480676760x^{12}y^{28} + 346212413088x^{10}y^{30} + 250274022525x^8y^{32} + 97769154240x^6y^{34} + 26022999450x^4y^{36} + 6110151480x^2y^{38} + 873268965y^{40}$
\end{itemize}

\subsection*{\texorpdfstring{$p=3$}{p=3}; genus-\texorpdfstring{$1$}{1}; complete}
\begin{itemize}
    \item $t_4 = x^4 + xy_1^3 + 3xy_1^2y_2 + 3xy_1y_2^2 + xy_2^3$
    \item $g_{12}=x^{12} + 22x^6y_1^6 + 220x^6y_1^3y_2^3 + 22x^6y_2^6 + 220x^3y_1^6y_2^3 + 220x^3y_1^3y_2^6 + y_1^{12} + 22y_1^6y_2^6 + y_2^{12}$
\end{itemize}

\subsection*{\texorpdfstring{$p=3$}{p=3}; genus-\texorpdfstring{$1$}{1}; Hamming}
\begin{itemize}
    \item $t_4 = x^4 + 8xy^3$
    \item $g_{12} = x^{12} + 264x^6y^6 + 440x^3y^9 + 24y^{12}$
\end{itemize}

\subsection*{\texorpdfstring{$p=3$}{p=3}; genus-\texorpdfstring{$2$}{2}; \texorpdfstring{$5$}{5}-variable}
\begin{itemize}
    \item $H_4 = x^{4} + 8x\sigma_{3} + 48\sigma_{1,1,1,1}$
    \item $H_6 = x^{6} - 20x^{3}\sigma_{3} + 360x^{2}\sigma_{1,1,1,1} - 8\sigma_{6} + 80\sigma_{3,3}$
    \item $H_{10} = x^{6}\sigma_{1,1,1,1} - x^{4}\sigma_{3,3} + x^{3}\sigma_{4,1,1,1} + 9x^{2}\sigma_{2,2,2,2} + x\sigma_{6,3} - 6x\sigma_{3,3,3} - 2\sigma_{7,1,1,1} + 2\sigma_{4,4,1,1}$
    \item $H_{12} = 3x^{8}\sigma_{1,1,1,1} + 5x^{6}\sigma_{3,3} - 33x^{5}\sigma_{4,1,1,1} + 243x^{4}\sigma_{2,2,2,2} - x^{3}\sigma_{6,3} - 102x^{3}\sigma_{3,3,3} + 30x^{2}\sigma_{7,1,1,1} + 78x^{2}\sigma_{4,4,1,1} - 108x\sigma_{5,2,2,2} - 4\sigma_{9,3} + 16\sigma_{6,6} - 8\sigma_{6,3,3} + 168\sigma_{3,3,3,3}$
    \item $H_{18} = 3x^{10}\sigma_{2,2,2,2} - 4x^{9}\sigma_{3,3,3} + 6x^{8}\sigma_{4,4,1,1} - 18x^{7}\sigma_{5,2,2,2} - x^{6}\sigma_{6,6} + 10x^{6}\sigma_{6,3,3} + 96x^{6}\sigma_{3,3,3,3} - 12x^{5}\sigma_{7,4,1,1} - 90x^{5}\sigma_{4,4,4,1} + 27x^{4}\sigma_{8,2,2,2} + 108x^{4}\sigma_{5,5,2,2} + 2x^{3}\sigma_{9,6} - 8x^{3}\sigma_{9,3,3} + 4x^{3}\sigma_{6,6,3} - 168x^{3}\sigma_{6,3,3,3} + 6x^{2}\sigma_{10,4,1,1} - 24x^{2}\sigma_{7,7,1,1} + 12x^{2}\sigma_{7,4,4,1} + 315x^{2}\sigma_{4,4,4,4} - 12x\sigma_{11,2,2,2} + 18x\sigma_{8,5,2,2} - 72x\sigma_{5,5,5,2} - \sigma_{12,6} + 2\sigma_{12,3,3} + 2\sigma_{9,9} - 2\sigma_{9,6,3} - 8\sigma_{9,3,3,3} + 6\sigma_{6,6,6} + 8\sigma_{6,6,3,3}$

    \item $(e_3^4)^+=x^{12} + 8x^{9}\sigma_{3} + 240x^{6}\sigma_{6} + 48x^{6}\sigma_{3,3} + 1296x^{5}\sigma_{4,1,1,1} + 14256x^{4}\sigma_{2,2,2,2} + 464x^{3}\sigma_{9} + 528x^{3}\sigma_{6,3} + 9696x^{3}\sigma_{3,3,3} + 2592x^{2}\sigma_{7,1,1,1} + 20736x^{2}\sigma_{4,4,1,1} + 51840x\sigma_{5,2,2,2} + 16\sigma_{12} + 64\sigma_{9,3} + 96\sigma_{6,6} + 3648\sigma_{6,3,3} + 76416\sigma_{3,3,3,3}$
    \item $g_{12}=x^{12} + 264x^{6}\sigma_{6} + 23760x^{4}\sigma_{2,2,2,2} + 440x^{3}\sigma_{9} + 10560x^{3}\sigma_{3,3,3} + 23760x^{2}\sigma_{4,4,1,1} + 47520x\sigma_{5,2,2,2} + 24\sigma_{12} + 528\sigma_{6,6} + 5280\sigma_{6,3,3} + 63360\sigma_{3,3,3,3}$
    \item $f_8^{2+}=x^{16} + 224x^{10}\sigma_{6} + 4032x^{8}\sigma_{2,2,2,2} + 2720x^{7}\sigma_{9} + 5376x^{7}\sigma_{3,3,3} + 30912x^{6}\sigma_{4,4,1,1} + 233856x^{5}\sigma_{5,2,2,2} + 3360x^{4}\sigma_{12} + 4032x^{4}\sigma_{6,6} + 83328x^{4}\sigma_{6,3,3} + 1838592x^{4}\sigma_{3,3,3,3} + 139776x^{3}\sigma_{7,4,1,1} + 1338624x^{3}\sigma_{4,4,4,1} + 306432x^{2}\sigma_{8,2,2,2} + 1870848x^{2}\sigma_{5,5,2,2} + 256x\sigma_{15} + 1792x\sigma_{9,6} + 32256x\sigma_{9,3,3} + 150528x\sigma_{6,6,3} + 2688000x\sigma_{6,3,3,3} + 10752\sigma_{10,4,1,1} + 39936\sigma_{7,7,1,1} + 311808\sigma_{7,4,4,1} + 2451456\sigma_{4,4,4,4}$
    \item $n_{20}=x^{20} + 120x^{14}\sigma_{6} + 4320x^{12}\sigma_{2,2,2,2} + 4360x^{11}\sigma_{9} + 960x^{11}\sigma_{3,3,3} + 720x^{10}\sigma_{4,4,1,1} + 112320x^{9}\sigma_{5,2,2,2} + 26280x^{8}\sigma_{12} + 7200x^{8}\sigma_{6,6} + 77760x^{8}\sigma_{6,3,3} + 1555200x^{8}\sigma_{3,3,3,3} + 241920x^{7}\sigma_{7,4,1,1} + 2138400x^{7}\sigma_{4,4,4,1} + 1263600x^{6}\sigma_{8,2,2,2} + 7404480x^{6}\sigma_{5,5,2,2} + 25728x^{5}\sigma_{15} + 11040x^{5}\sigma_{9,6} + 360000x^{5}\sigma_{9,3,3} + 1676160x^{5}\sigma_{6,6,3} + 33442560x^{5}\sigma_{6,3,3,3} + 583200x^{4}\sigma_{10,4,1,1} + 2004480x^{4}\sigma_{7,7,1,1} + 17668800x^{4}\sigma_{7,4,4,1} + 156654000x^{4}\sigma_{4,4,4,4} + 1200960x^{3}\sigma_{11,2,2,2} + 21206880x^{3}\sigma_{8,5,2,2} + 119232000x^{3}\sigma_{5,5,5,2} + 2560x^{2}\sigma_{18} + 10800x^{2}\sigma_{12,6} + 144480x^{2}\sigma_{12,3,3} + 26720x^{2}\sigma_{9,9} + 1550880x^{2}\sigma_{9,6,3} + 30864000x^{2}\sigma_{9,3,3,3} + 6904800x^{2}\sigma_{6,6,6} + 132462720x^{2}\sigma_{6,6,3,3} + 48960x\sigma_{13,4,1,1} + 552960x\sigma_{10,7,1,1} + 4861440x\sigma_{10,4,4,1} + 16329600x\sigma_{7,7,4,1} + 140616000x\sigma_{7,4,4,4} + 43200\sigma_{14,2,2,2} + 1019520\sigma_{11,5,2,2} + 3170880\sigma_{8,8,2,2} + 17141760\sigma_{8,5,5,2} + 94151808\sigma_{5,5,5,5}$
    \item $q_{24}=x^{24} + 4048x^{15}\sigma_{9} + 61824x^{12}\sigma_{12} + 485760x^{12}\sigma_{3,3,3,3} + 1092960x^{11}\sigma_{4,4,4,1} + 5246208x^{10}\sigma_{5,5,2,2} + 242880x^{9}\sigma_{15} + 1943040x^{9}\sigma_{6,6,3} + 35460480x^{9}\sigma_{6,3,3,3} + 4371840x^{8}\sigma_{7,7,1,1} + 34974720x^{8}\sigma_{7,4,4,1} + 278704800x^{8}\sigma_{4,4,4,4} + 85250880x^{7}\sigma_{8,5,2,2} + 432812160x^{7}\sigma_{5,5,5,2} + 198352x^{6}\sigma_{18} + 202400x^{6}\sigma_{9,9} + 14572800x^{6}\sigma_{9,6,3} + 298742400x^{6}\sigma_{9,3,3,3} + 55959552x^{6}\sigma_{6,6,6} + 1141050240x^{6}\sigma_{6,6,3,3} + 14864256x^{5}\sigma_{10,7,1,1} + 133341120x^{5}\sigma_{10,4,4,1} + 415324800x^{5}\sigma_{7,7,4,1} + 3724807680x^{5}\sigma_{7,4,4,4} + 144270720x^{4}\sigma_{11,5,2,2} + 386907840x^{4}\sigma_{8,8,2,2} + 2216522880x^{4}\sigma_{8,5,5,2} + 12708938880x^{4}\sigma_{5,5,5,5} + 24288x^{3}\sigma_{21} + 121440x^{3}\sigma_{12,9} + 10929600x^{3}\sigma_{12,6,3} + 212277120x^{3}\sigma_{12,3,3,3} + 25745280x^{3}\sigma_{9,9,3} + 111481920x^{3}\sigma_{9,6,6} + 2169889920x^{3}\sigma_{9,6,3,3} + 9336792960x^{3}\sigma_{6,6,6,3} + 4371840x^{2}\sigma_{13,7,1,1} + 37160640x^{2}\sigma_{13,4,4,1} + 9618048x^{2}\sigma_{10,10,1,1} + 284169600x^{2}\sigma_{10,7,4,1} + 2421999360x^{2}\sigma_{10,4,4,4} + 996779520x^{2}\sigma_{7,7,7,1} + 8503228800x^{2}\sigma_{7,7,4,4} + 13115520x\sigma_{14,5,2,2} + 78693120x\sigma_{11,8,2,2} + 430189056x\sigma_{11,5,5,2} + 1298436480x\sigma_{8,8,5,2} + 7082380800x\sigma_{8,5,5,5} + 48\sigma_{24} + 97152\sigma_{15,6,3} + 3886080\sigma_{15,3,3,3} + 2208\sigma_{12,12} + 485760\sigma_{12,9,3} + 1991616\sigma_{12,6,6} + 81121920\sigma_{12,6,3,3} + 5343360\sigma_{9,9,6} + 217620480\sigma_{9,9,3,3} + 889912320\sigma_{9,6,6,3} + 3642908544\sigma_{6,6,6,6}$
    \item $n_{28}=x^{28} + 2184x^{19}\sigma_{9} + 78624x^{16}\sigma_{12} + 78624x^{16}\sigma_{3,3,3,3} + 117936x^{15}\sigma_{4,4,4,1} + 1179360x^{14}\sigma_{5,5,2,2} + 768096x^{13}\sigma_{15} + 628992x^{13}\sigma_{6,6,3} + 12186720x^{13}\sigma_{6,3,3,3} + 1808352x^{12}\sigma_{7,7,1,1} + 16825536x^{12}\sigma_{7,4,4,1} + 152491248x^{12}\sigma_{4,4,4,4} + 60383232x^{11}\sigma_{8,5,2,2} + 346731840x^{11}\sigma_{5,5,5,2} + 2159976x^{10}\sigma_{18} + 205296x^{10}\sigma_{9,9} + 16275168x^{10}\sigma_{9,6,3} + 324166752x^{10}\sigma_{9,3,3,3} + 70918848x^{10}\sigma_{6,6,6} + 1404775008x^{10}\sigma_{6,6,3,3} + 28383264x^{9}\sigma_{10,7,1,1} + 244756512x^{9}\sigma_{10,4,4,1} + 863212896x^{9}\sigma_{7,7,4,1} + 7463933568x^{9}\sigma_{7,4,4,4} + 480471264x^{8}\sigma_{11,5,2,2} + 1457688960x^{8}\sigma_{8,8,2,2} + 8083097568x^{8}\sigma_{8,5,5,2} + 44798461344x^{8}\sigma_{5,5,5,5} + 1555632x^{7}\sigma_{21} + 825552x^{7}\sigma_{12,9} + 71233344x^{7}\sigma_{12,6,3} + 1430249184x^{7}\sigma_{12,3,3,3} + 191842560x^{7}\sigma_{9,9,3} + 796539744x^{7}\sigma_{9,6,6} + 16019246880x^{7}\sigma_{9,6,3,3} + 66542085792x^{7}\sigma_{6,6,6,3} + 65336544x^{6}\sigma_{13,7,1,1} + 575291808x^{6}\sigma_{13,4,4,1} + 160864704x^{6}\sigma_{10,10,1,1} + 4793862528x^{6}\sigma_{10,7,4,1} + 42165658080x^{6}\sigma_{10,4,4,4} + 16266676608x^{6}\sigma_{7,7,7,1} + 143039149344x^{6}\sigma_{7,7,4,4} + 591802848x^{5}\sigma_{14,5,2,2} + 3915239328x^{5}\sigma_{11,8,2,2} + 22031860032x^{5}\sigma_{11,5,5,2} + 64214736768x^{5}\sigma_{8,8,5,2} + 361446714720x^{5}\sigma_{8,5,5,5} + 216216x^{4}\sigma_{24} + 550368x^{4}\sigma_{15,9} + 43950816x^{4}\sigma_{15,6,3} + 873040896x^{4}\sigma_{15,3,3,3} + 1140048x^{4}\sigma_{12,12} + 242555040x^{4}\sigma_{12,9,3} + 1025650080x^{4}\sigma_{12,6,6} + 20353001760x^{4}\sigma_{12,6,3,3} + 2654660736x^{4}\sigma_{9,9,6} + 52733274048x^{4}\sigma_{9,9,3,3} + 222650273664x^{4}\sigma_{9,6,6,3} + 939975158304x^{4}\sigma_{6,6,6,6} + 18948384x^{3}\sigma_{16,7,1,1} + 164795904x^{3}\sigma_{16,4,4,1} + 89867232x^{3}\sigma_{13,10,1,1} + 2695938336x^{3}\sigma_{13,7,4,1} + 23434826688x^{3}\sigma_{13,4,4,4} + 6360524352x^{3}\sigma_{10,10,4,1} + 21911408064x^{3}\sigma_{10,7,7,1} + 190416084768x^{3}\sigma_{10,7,4,4} + 656166655872x^{3}\sigma_{7,7,7,4} + 69818112x^{2}\sigma_{17,5,2,2} + 871547040x^{2}\sigma_{14,8,2,2} + 4844339136x^{2}\sigma_{14,5,5,2} + 1900656576x^{2}\sigma_{11,11,2,2} + 31302573120x^{2}\sigma_{11,8,5,2} + 174091934016x^{2}\sigma_{11,5,5,5} + 92717509248x^{2}\sigma_{8,8,8,2} + 515629872576x^{2}\sigma_{8,8,5,5} + 2240x\sigma_{27} + 8736x\sigma_{18,9} + 1651104x\sigma_{18,6,3} + 35066304x\sigma_{18,3,3,3} + 78624x\sigma_{15,12} + 16353792x\sigma_{15,9,3} + 67773888x\sigma_{15,6,6} + 1441020672x\sigma_{15,6,3,3} + 33179328x\sigma_{12,12,3} + 366151968x\sigma_{12,9,6} + 7765692480x\sigma_{12,9,3,3} + 32394974976x\sigma_{12,6,6,3} + 962951808x\sigma_{9,9,9} + 85272288192x\sigma_{9,9,6,3} + 355682553408x\sigma_{9,6,6,6} + 157248\sigma_{19,7,1,1} + 1257984\sigma_{19,4,4,1} + 1100736\sigma_{16,10,1,1} + 36638784\sigma_{16,7,4,1} + 339655680\sigma_{16,4,4,4} + 2322432\sigma_{13,13,1,1} + 169670592\sigma_{13,10,4,1} + 577729152\sigma_{13,7,7,1} + 5364201024\sigma_{13,7,4,4} + 1384411392\sigma_{10,10,7,1} + 12851879040\sigma_{10,10,4,4} + 43757400960\sigma_{10,7,7,4} + 149000477184\sigma_{7,7,7,7}$
    \item {$p_{36}=x^{36} + 42840x^{24}\sigma_{12} + 1400256x^{21}\sigma_{15} + 7623072x^{20}\sigma_{4,4,4,4} + 24910848x^{19}\sigma_{5,5,5,2} + 18452280x^{18}\sigma_{18} + 9782208x^{18}\sigma_{6,6,6} + 170694144x^{18}\sigma_{6,6,3,3} + 185538816x^{17}\sigma_{7,7,4,1} + 1483017984x^{17}\sigma_{7,4,4,4} + 605035440x^{16}\sigma_{8,8,2,2} + 3072523968x^{16}\sigma_{8,5,5,2} + 15599008512x^{16}\sigma_{5,5,5,5} + 90370368x^{15}\sigma_{21} + 157572864x^{15}\sigma_{9,9,3} + 603285120x^{15}\sigma_{9,6,6} + 12218849280x^{15}\sigma_{9,6,3,3} + 46704079872x^{15}\sigma_{6,6,6,3} + 283889664x^{14}\sigma_{10,10,1,1} + 7863426432x^{14}\sigma_{10,7,4,1} + 69667299072x^{14}\sigma_{10,4,4,4} + 24471383040x^{14}\sigma_{7,7,7,1} + 217041168384x^{14}\sigma_{7,7,4,4} + 14960668032x^{13}\sigma_{11,8,2,2} + 84819792384x^{13}\sigma_{11,5,5,2} + 227138580864x^{13}\sigma_{8,8,5,2} + 1288085545728x^{13}\sigma_{8,5,5,5} + 162663480x^{12}\sigma_{24} + 12328128x^{12}\sigma_{12,12} + 2401106112x^{12}\sigma_{12,9,3} + 10221369408x^{12}\sigma_{12,6,6} + 203852950272x^{12}\sigma_{12,6,3,3} + 24347093184x^{12}\sigma_{9,9,6} + 485106177024x^{12}\sigma_{9,9,3,3} + 2064173027328x^{12}\sigma_{9,6,6,3} + 8781821010432x^{12}\sigma_{6,6,6,6} + 2664520704x^{11}\sigma_{13,10,1,1} + 80693286912x^{11}\sigma_{13,7,4,1} + 703868994432x^{11}\sigma_{13,4,4,4} + 174816105984x^{11}\sigma_{10,10,4,1} + 606900404736x^{11}\sigma_{10,7,7,1} + 5295133983744x^{11}\sigma_{10,7,4,4} + 18386284234752x^{11}\sigma_{7,7,7,4} + 95186230272x^{10}\sigma_{14,8,2,2} + 531541211904x^{10}\sigma_{14,5,5,2} + 190908043776x^{10}\sigma_{11,11,2,2} + 3179984254848x^{10}\sigma_{11,8,5,2} + 17753367504384x^{10}\sigma_{11,5,5,5} + 9490843304352x^{10}\sigma_{8,8,8,2} + 52982537795712x^{10}\sigma_{8,8,5,5} + 97808480x^{9}\sigma_{27} + 41851008x^{9}\sigma_{15,12} + 9403610112x^{9}\sigma_{15,9,3} + 39337832448x^{9}\sigma_{15,6,6} + 788021932032x^{9}\sigma_{15,6,3,3} + 17634109248x^{9}\sigma_{12,12,3} + 196174994112x^{9}\sigma_{12,9,6} + 3929034633984x^{9}\sigma_{12,9,3,3} + 16451932172544x^{9}\sigma_{12,6,6,3} + 520232329920x^{9}\sigma_{9,9,9} + 43641373519872x^{9}\sigma_{9,9,6,3} + 182738440461312x^{9}\sigma_{9,6,6,6} + 6334684704x^{8}\sigma_{16,10,1,1} + 189831736512x^{8}\sigma_{16,7,4,1} + 1663735706352x^{8}\sigma_{16,4,4,4} + 11289431808x^{8}\sigma_{13,13,1,1} + 815512599936x^{8}\sigma_{13,10,4,1} + 2787489580032x^{8}\sigma_{13,7,7,1} + 24428579975424x^{8}\sigma_{13,7,4,4} + 6728848816896x^{8}\sigma_{10,10,7,1} + 58969764199872x^{8}\sigma_{10,10,4,4} + 201563406726912x^{8}\sigma_{10,7,7,4} + 688963502518272x^{8}\sigma_{7,7,7,7} + 133927886592x^{7}\sigma_{17,8,2,2} + 751043971584x^{7}\sigma_{17,5,5,2} + 508005043200x^{7}\sigma_{14,11,2,2} + 8369539132032x^{7}\sigma_{14,8,5,2} + 46942003851264x^{7}\sigma_{14,5,5,5} + 18700706608128x^{7}\sigma_{11,11,5,2} + 54933192264960x^{7}\sigma_{11,8,8,2} + 308100660291072x^{7}\sigma_{11,8,5,5} + 905034612811392x^{7}\sigma_{8,8,8,5} + 16210656x^{6}\sigma_{30} + 35241408x^{6}\sigma_{18,12} + 7718602752x^{6}\sigma_{18,9,3} + 32508255168x^{6}\sigma_{18,6,6} + 648658662912x^{6}\sigma_{18,6,3,3} + 59182848x^{6}\sigma_{15,15} + 26388676224x^{6}\sigma_{15,12,3} + 289659991680x^{6}\sigma_{15,9,6} + 5782341602304x^{6}\sigma_{15,9,3,3} + 24323586508800x^{6}\sigma_{15,6,6,3} + 606963749184x^{6}\sigma_{12,12,6} + 12112855658496x^{6}\sigma_{12,12,3,3} + 1584516656448x^{6}\sigma_{12,9,9} + 133039574467200x^{6}\sigma_{12,9,6,3} + 559634448701952x^{6}\sigma_{12,6,6,6} + 347372998986240x^{6}\sigma_{9,9,9,3} + 1461238325171712x^{6}\sigma_{9,9,6,6} + 2935954944x^{5}\sigma_{19,10,1,1} + 87908620032x^{5}\sigma_{19,7,4,1} + 767583423360x^{5}\sigma_{19,4,4,4} + 9124831872x^{5}\sigma_{16,13,1,1} + 651426694848x^{5}\sigma_{16,10,4,1} + 2237005548288x^{5}\sigma_{16,7,7,1} + 19532475886464x^{5}\sigma_{16,7,4,4} + 1291600090368x^{5}\sigma_{13,13,4,1} + 10540187527680x^{5}\sigma_{13,10,7,1} + 92039967373824x^{5}\sigma_{13,10,4,4} + 316055791779840x^{5}\sigma_{13,7,7,4} + 25044768131328x^{5}\sigma_{10,10,10,1} + 750971885112576x^{5}\sigma_{10,10,7,4} + 2578751273428992x^{5}\sigma_{10,7,7,7} + 32996871072x^{4}\sigma_{20,8,2,2} + 184460599296x^{4}\sigma_{20,5,5,2} + 209254765824x^{4}\sigma_{17,11,2,2} + 3451274346816x^{4}\sigma_{17,8,5,2} + 19289048078592x^{4}\sigma_{17,5,5,5} + 396221372928x^{4}\sigma_{14,14,2,2} + 14363443611648x^{4}\sigma_{14,11,5,2} + 42385461910848x^{4}\sigma_{14,8,8,2} + 236878602225408x^{4}\sigma_{14,8,5,5} + 93220061632128x^{4}\sigma_{11,11,8,2} + 520975521073152x^{4}\sigma_{11,11,5,5} + 1537400704394880x^{4}\sigma_{11,8,8,5} + 4536877857765552x^{4}\sigma_{8,8,8,8} + 471240x^{3}\sigma_{33} + 4151808x^{3}\sigma_{21,12} + 925108992x^{3}\sigma_{21,9,3} + 3864216960x^{3}\sigma_{21,6,6} + 78183088128x^{3}\sigma_{21,6,3,3} + 10927872x^{3}\sigma_{18,15} + 5130910080x^{3}\sigma_{18,12,3} + 56315397888x^{3}\sigma_{18,9,6} + 1137997177344x^{3}\sigma_{18,9,3,3} + 4769267392512x^{3}\sigma_{18,6,6,3} + 9286027776x^{3}\sigma_{15,15,3} + 210945491712x^{3}\sigma_{15,12,6} + 4261076379648x^{3}\sigma_{15,12,3,3} + 553281096960x^{3}\sigma_{15,9,9} + 46853510570496x^{3}\sigma_{15,9,6,3} + 196385282168832x^{3}\sigma_{15,6,6,6} + 1140830521920x^{3}\sigma_{12,12,9} + 96605797701888x^{3}\sigma_{12,12,6,3} + 253409054957568x^{3}\sigma_{12,9,9,3} + 1062158899200768x^{3}\sigma_{12,9,6,6} + 2786158737953280x^{3}\sigma_{9,9,9,6} + 148172544x^{2}\sigma_{22,10,1,1} + 4534068096x^{2}\sigma_{22,7,4,1} + 40049857728x^{2}\sigma_{22,4,4,4} + 739570176x^{2}\sigma_{19,13,1,1} + 53393523840x^{2}\sigma_{19,10,4,1} + 182847034368x^{2}\sigma_{19,7,7,1} + 1615656499200x^{2}\sigma_{19,7,4,4} + 1303596720x^{2}\sigma_{16,16,1,1} + 182800649664x^{2}\sigma_{16,13,4,1} + 1492875864576x^{2}\sigma_{16,10,7,1} + 13195153261728x^{2}\sigma_{16,10,4,4} + 45148884057216x^{2}\sigma_{16,7,7,4} + 2914095674880x^{2}\sigma_{13,13,7,1} + 25758663095808x^{2}\sigma_{13,13,4,4} + 6956327865600x^{2}\sigma_{13,10,10,1} + 210378292892928x^{2}\sigma_{13,10,7,4} + 719835570026496x^{2}\sigma_{13,7,7,7} + 502179960066048x^{2}\sigma_{10,10,10,4} + 1718272192951296x^{2}\sigma_{10,10,7,7} + 585816192x\sigma_{23,8,2,2} + 3307032576x\sigma_{23,5,5,2} + 5787307008x\sigma_{20,11,2,2} + 96102320832x\sigma_{20,8,5,2} + 543693593088x\sigma_{20,5,5,5} + 18259534080x\sigma_{17,14,2,2} + 671525724672x\sigma_{17,11,5,2} + 1974389704416x\sigma_{17,8,8,2} + 11169386725248x\sigma_{17,8,5,5} + 1250577446400x\sigma_{14,14,5,2} + 8125162773120x\sigma_{14,11,8,2} + 45961904867328x\sigma_{14,11,5,5} + 135150019081344x\sigma_{14,8,8,5} + 17951983810560x\sigma_{11,11,11,2} + 298611719596800x\sigma_{11,11,8,5} + 878053151595456x\sigma_{11,8,8,8} + 888\sigma_{36} + 75888\sigma_{24,12} + 6036768\sigma_{24,9,3} + 25816608\sigma_{24,6,6} + 304981632\sigma_{24,6,3,3} + 58752\sigma_{21,15} + 51633216\sigma_{21,12,3} + 570021696\sigma_{21,9,6} + 6717233664\sigma_{21,9,3,3} + 28511953920\sigma_{21,6,6,3} + 517488\sigma_{18,18} + 151560576\sigma_{18,15,3} + 3485506464\sigma_{18,12,6} + 41079006720\sigma_{18,12,3,3} + 9110455584\sigma_{18,9,9} + 455652428544\sigma_{18,9,6,3} + 1933016120064\sigma_{18,6,6,6} + 6232372992\sigma_{15,15,6} + 73489195008\sigma_{15,15,3,3} + 33740451072\sigma_{15,12,9} + 1687434326784\sigma_{15,12,6,3} + 4410560738304\sigma_{15,9,9,3} + 18712436954112\sigma_{15,9,6,6} + 69889836960\sigma_{12,12,12} + 9136054189440\sigma_{12,12,9,3} + 38760897893760\sigma_{12,12,6,6} + 101310135634944\sigma_{12,9,9,6} + 264799847928960\sigma_{9,9,9,9}$}
\end{itemize}

\subsection*{\texorpdfstring{$p=3$}{p=3}; genus-\texorpdfstring{$2$}{2}; simple}
\begin{itemize}
    \item $t_4 = h_4 = x^4 + 32xy^3 + 48y^4$
    \item $h_6  = x^6 - 80x^3y^3 + 360x^2y^4 + 448y^6$
    \item $h_{10} = x^6y^4 - 6x^4y^6 + 4x^3y^7 + 9x^2y^8 - 12xy^9 + 4y^{10}$
    \item $h_{12} = 3x^8y^4 + 30x^6y^6 - 132x^5y^7 + 243x^4y^8 - 420x^3y^9 + 588x^2y^{10} - 432xy^{11} + 120y^{12}$
    \item $h_{18} = 3x^{10}y^8 - 16x^9y^9 + 36x^8y^{10} - 72x^7y^{11} + 210x^6y^{12} - 504x^5y^{13} + 756x^4y^{14} - 696x^3y^{15} + 387x^2y^{16} - 120xy^{17} + 16y^{18}$
    \item $(e_3^4)^+=x^{12} + 32 x^{9} y^{3} + 1248 x^{6} y^{6} + 5184 x^{5} y^{7} + 14256 x^{4} y^{8} + 46976 x^{3} y^{9} + 134784 x^{2} y^{10} + 207360 x y^{11} + 121600 y^{12}$
    \item $g_{12}=x^{12} + 1056 x^{6} y^{6} + 23760 x^{4} y^{8} + 44000 x^{3} y^{9} + 142560 x^{2} y^{10} + 190080 x y^{11} + 129984 y^{12}$
    \item $f_8^{2+}=x^{16} + 896 x^{10} y^{6} + 4032 x^{8} y^{8} + 32384 x^{7} y^{9} + 185472 x^{6} y^{10} + 935424 x^{5} y^{11} + 2876160 x^{4} y^{12} + 7031808 x^{3} y^{13} + 12450816 x^{2} y^{14} + 12967936 x y^{15} + 6561792 y^{16}$
    \item $n_{20}=x^{20} + 480 x^{14} y^{6} + 4320 x^{12} y^{8} + 21280 x^{11} y^{9} + 4320 x^{10} y^{10} + 449280 x^{9} y^{11} + 2636640 x^{8} y^{12} + 11456640 x^{7} y^{13} + 49481280 x^{6} y^{14} + 158439552 x^{5} y^{15} + 387704880 x^{4} y^{16} + 736214400 x^{3} y^{17} + 985106560 x^{2} y^{18} + 823979520 x y^{19} + 331285248 y^{20}$
    \item $q_{24}=x^{24} + 16192 x^{15} y^{9} + 733056 x^{12} y^{12} + 4371840 x^{11} y^{13} + 31477248 x^{10} y^{14} + 166129920 x^{9} y^{15} + 724632480 x^{8} y^{16} + 2754259200 x^{7} y^{17} + 8616864256 x^{6} y^{18} + 21661592832 x^{5} y^{19} + 43359909120 x^{4} y^{20} + 66145550592 x^{3} y^{21} + 72070656768 x^{2} y^{22} + 50174733312 x y^{23} + 16718609664 y^{24}$
    \item $n_{28}=x^{28} + 8736 x^{19} y^{9} + 393120 x^{16} y^{12} + 471744 x^{15} y^{13} + 7076160 x^{14} y^{14} + 59367168 x^{13} y^{15} + 365247792 x^{12} y^{16} + 2111526144 x^{11} y^{17} + 10409468160 x^{10} y^{18} + 43491966336 x^{9} y^{19} + 156307421088 x^{8} y^{20} + 477706619520 x^{7} y^{21} + 1215669663936 x^{6} y^{22} + 2534830526592 x^{5} y^{23} + 4226960451168 x^{4} y^{24} + 5410647994752 x^{3} y^{25} + 4993111154304 x^{2} y^{26} + 2959642262528 x y^{27} + 845470835712 y^{28}$
    \item $p_{36}=x^{36} + 171360 x^{24} y^{12} + 5601024 x^{21} y^{15} + 7623072 x^{20} y^{16} + 99643392 x^{19} y^{17} + 1137102816 x^{18} y^{18} + 8158537728 x^{17} y^{19} + 56099508768 x^{16} y^{20} + 342934288128 x^{15} y^{21} + 1869227311104 x^{14} y^{22} + 9075370678272 x^{13} y^{23} + 39381942524256 x^{12} y^{24} + 151251431984640 x^{11} y^{25} + 511857869694336 x^{10} y^{26} + 1516377481513856 x^{9} y^{27} + 3899808948616128 x^{8} y^{28} + 8606305838605824 x^{7} y^{29} + 16064600825496960 x^{6} y^{30} + 24874652487094272 x^{5} y^{31} + 31093556244553008 x^{4} y^{32} + 30150750575967264 x^{3} y^{33} + 21283267031271072 x^{2} y^{34} + 9729373540980096 x y^{35} + 2162098038231744 y^{36}$
\end{itemize}

\end{document}